# Stacking-dependent spin tensors of boron vacancies in hexagonal boron nitride bilayers

Theodore Scharlotta[1] and Daniel Hashemi[2]*

[1] Department of Chemical Engineering, Rose-Hulman Institute of Technology, 5500 Wabash Avenue, Terre Haute, Indiana 47803, USA

[2] Department of Physics, Optical Engineering, and NanoEngineering, Rose-Hulman Institute of Technology, 5500 Wabash Avenue, Terre Haute, Indiana 47803, USA

*Corresponding author: hashemi@rose-hulman.edu

ORCID: Theodore Scharlotta 0009-0007-7485-717X; Daniel Hashemi 0000-0001-7328-1032

## Abstract

The negatively charged boron vacancy ($V_{\mathrm{B}}^{-}$) in hexagonal boron nitride (hBN) is a spin sensor. We use density-functional theory to map its zero-field-splitting and first-shell $^{14}\mathrm{N}$ hyperfine tensors across hBN bilayer registries. For four undomed registry pairs referenced to AA or AA′, same-cell differences in the axial parameter $D$ retain their signs in 6×6 and 8×8 cells and in the available fixed-geometry hybrid tests. Their 13.8–28.6 MHz magnitudes exceed their own empirical margins but not the 29.49 MHz class-wide margin set by a domed endpoint. Doming, a displacement of the three vacancy-neighbor nitrogens toward the other layer, changes selected contrasts; the axial parameter at domed 8×8 A′B is 30.8 MHz lower than at AA′. Mean first-shell nitrogen $A_{zz}$ shifts are about 0.7 MHz or less. Twisted-cell offsets differ from aligned estimates by up to 9.2 MHz in the comparison with 8×8 cells. Registry mismatch prevents isolating a twist effect at fixed registry. At 300 K, 50 mT and $10^{11}$ $\mathrm{cm}^{-2}$, the conditional moiré model predicts 5–16 MHz extra broadening and 1.3–1.6 times worse single-quantum sensitivity at fixed readout. Interpreting vacancy spectra requires joint control of stacking and local structural relaxation.

## 1 Introduction

The negatively charged boron vacancy, $V_{\mathrm{B}}^{-}$, is a room-temperature spin-triplet sensor in hexagonal boron nitride (hBN), read out by optically detected magnetic resonance (ODMR) [1]. Thin defect-bearing flakes enable magnetic imaging close to samples [2], but temperature, pressure, and strain also influence the axial zero-field parameter $D$ [3–7]. A neighboring layer may introduce a stacking-dependent shift; parallel hBN bilayers have oppositely polarized AB and BA registries [8–10], small-angle reconstruction redistributes local stackings [11], and twist changes the optical transitions of other hBN defects [12,13].

Density-functional theory (DFT) predicts stacking- and twist-dependent optical spectra of carbon and Stone–Wales defects [14], and proximity-induced exchange at vacancies near magnetic substrates [15]. We used DFT to study the ground-state vacancy spin tensor in hBN bilayers. A registry-dependent shift in the axial parameter could reveal local stacking while adding sensing offsets, provided the structural response is controlled.

Existing vacancy studies have yet to resolve the full registry dependence of intrinsic zero-field-splitting (ZFS) and hyperfine tensors. Calculated monolayer and bulk $D$ are nearly equal in one hybrid-functional treatment [16]. Hybrid calculations (32% exchange) with spin decontamination give $D = 3.19 / 3.44$ GHz for hBN/rBN and address spin–phonon relaxation [17]; rBN ODMR lies near 3.45 GHz [18]. Further polytype work predicts enhanced emission with comparable spin properties [19]. Few-layer experiments find little thickness dependence of $D$ but reduced transverse splitting $E$ [20]; multireference calculations find weaker response to vertical than in-plane compression [21]. Coherence calculations vary external bath couplings while fixing local defect parameters and first-shell tensors [22]. Calculations of vacancy-induced AB/BA energetic inequivalence and weak spin–orbit anisotropy do not provide registry-resolved ZFS or hyperfine tensors [23].

We mapped the full tensor across aligned registries, tested it in twisted cells, and examined its ensemble consequences under the model assumptions. Our main results are same-cell registry contrasts, with relaxation-dependent exceptions. Absolute $D$ is less reliable. Our monolayer value changed from 2929.99 to 2860.06 MHz between $6 \times 6$ and $8 \times 8$, versus approximately 3480 MHz experimentally [1]. We therefore tested differences within matched cells rather than inferring absolute MHz accuracy.

## 2 Theory and computational approach

### Spin Hamiltonian and geometry

For an electronic spin $S = 1$ coupled to surrounding nuclei, in ordinary frequency units,

$$\frac{H}{h} = S \cdot D \cdot S + \gamma_e B \cdot S + \sum_k S \cdot A_k \cdot I_k - \sum_k \gamma_{n,k} B \cdot I_k . \tag{1}$$

The traceless spin–spin ZFS tensor $D$ and hyperfine tensors $A_k$ are in MHz; $\gamma_e = g \mu_{\mathrm{B}} / h$ and $\gamma_{n,k}$ are in MHz $T^{-1}$, and the spin operators are dimensionless. The ensemble model includes the nuclear Zeeman term. The first-shell $^{14}N$ quadrupole term, $\sum_k I_k \cdot Q_k \cdot I_k$, is omitted from Eq. (1). Separate tests using experimental quadrupole parameters measured at 25 K [46], with and without DFT electric-field-gradient increments, changed normalized single-quantum sensitivity ratios by at most 1.56% under the tested conditions (Sec. 6, SI Sec. S7). Taking $z'$ along the eigenvector with largest absolute eigenvalue,

$$S \cdot D \cdot S = D \left[ S_{z'}^2 - \frac{S(S+1)}{3} \right] + E \left( S_{x'}^2 - S_{y'}^2 \right), D = \frac{3}{2} D_{z'z'}, E = \frac{D_{x'x'} - D_{y'y'}}{2} \geq 0 . \tag{2}$$

The transverse axes are ordered to make $E$ nonnegative. The spin axis tilts by $\beta$ from the sheet normal $c$. Principal $D$ differs from $D_c = (3/2) D_{cc}$: for $E \ll D$, $D - D_c \simeq (3/2) D \sin^2 \beta$. Spectra use the full Hamiltonian, rather than replacing principal $D$ by the lab-frame component. Unless specified otherwise, $D$ denotes the principal value. Hyperfine shifts $\Delta A_{zz}$ refer to the lab-frame component along $c$, averaged over the three vacancy-neighbor nitrogens.

The vacancy occupies the lower layer; the upper layer is parallel (P) or rotated by 60° (AP), interchanging its B/N sublattices (Fig. 1). Shifts $s = s_1 a_1 + s_2 a_2$ at $(0,0)$, $(1/3,1/3)$ and $(2/3,2/3)$ yield AA, AB, BA for P and AA′, A′B, AB′ for AP. These sites have $C_{3v}$ symmetry, whereas mirror-line and generic sites have $C_s$ and $C_1$ symmetry. We sampled ten inequivalent shifts per orientation in $6 \times 6$ cells, and eighteen of twenty $8 \times 8$ counterparts were complete at the 5 November 2026 freeze. Figure 3 omits the unfinished AP shifts (1/6, 1/6) and (1/6, 1/3). The twisted-cell angles, measured from the nearest aligned orientation, are $\delta$ = 7.341°, 9.430° and 21.787° ($\theta = \delta$ for P, $60° - \delta$ for AP). The named sites in the twisted cells are labeled by the ideal registry they most closely approximate. Only the AA- and AA′-type sites match exactly; the AB-, BA-, A′B-, and AB′-type sites are offset by 0.19–0.55 Å (SI Sec. S6). SI Sec. S1 indexes the cell and grid records.

### Electronic structure and accepted states

We used VASP 6.6.1 [24,25], the projector-augmented-wave method [26,27], PBE [28] and D3(BJ) dispersion [29,30], abbreviated PBE-D3. Defect cells used a 550 eV cutoff, $\Gamma$ sampling, 25 Å height along $c$, charge $-1$ and $S_z = 1$. Normal-direction Coulomb truncation suppresses electrostatic coupling between periodic slab images along the sheet normal [31–34]. In-plane image effects remain, and the spin–spin interaction requires a separate convergence test.

The 24 lower-layer atoms within 4.7 Å of the vacancy relaxed freely. All other atoms could move only normal to the sheets, preserving registry and excluding in-plane moiré reconstruction. SI Sec. S1.1 gives force criteria and the $8 \times 8$ AA exception. We classify a structure as domed when the mean height of the three vacancy-neighbor nitrogens exceeds that of the defect-layer atoms in a 4–7 Å annulus by more than 0.10 Å toward the partner layer (SI Sec. S4).

Tensor statics used $10^{-8}$ eV electronic tolerance, spin–spin ZFS without spin decontamination or spin–orbit terms [35,36], and core-polarized hyperfine tensors including $A_{1c}$ [37]. HSE06 [38–40] tested the $6 \times 6$ monolayer, AA, AB, BA and AA′ at fixed PBE-D3 geometries without the D3 correction. Omitting D3 leaves the fixed-geometry Kohn–Sham potential unchanged. These HSE06 statics test electronic sensitivity, not fully relaxed hybrid behavior.

Acceptance requires convergence, charge/spin consistency, registry preservation and applicable tensor symmetry (SI Sec. S1). The normal vacancy state has positive $D$ and approximately 1.33 $\mu_{\mathrm{B}}$ on its three nitrogen neighbors in PBE. The 13.17° calculations yielded only states with negative $D$ (SI Fig. S3). We exclude those cells and the rejected 21.79° monolayer reference. These attempts establish neither state absence nor energetic ordering. The validated 7.34° aligned AA reference remains held under a prespecified rule to avoid comparisons across domed and undomed geometries (SI Sec. S3.1).

Thirty of the 73 production and reference rows, including $8 \times 8$ AB and AB′, have relaxation histories flagged for abrupt self-consistent-field (SCF) energy excursions of unknown origin. All 30 flagged relaxations ran on Anvil (SI Sec. S8). The full 103-row table also includes checks, held and excluded calculations. Accepted tensor statics are event-free and agree across platforms to approximately $10^{-7}$ MHz on identical inputs. Two rejected relaxations were repeated cleanly; bounding structural-path errors still requires representative clean rerelaxations (SI Sec. S8).

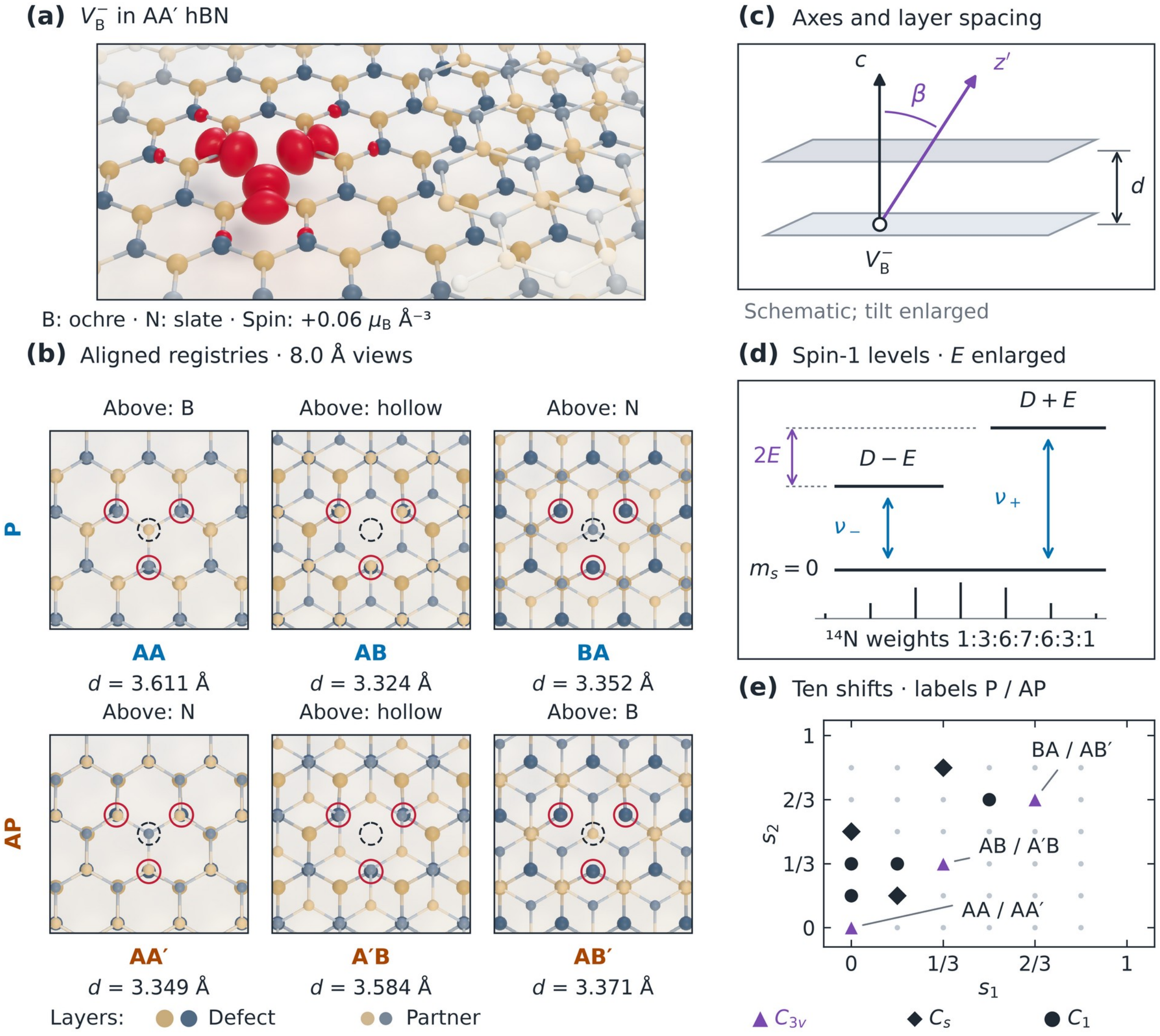

Figure 1. Bilayer geometry and registry. (a) 6×6 PBE-D3 AA′ $V_B^-$: B ochre, N slate; +0.06 $\mu_B$ $Å^{-3}$ magnetization red; upper layer partly cut away. (b) Six aligned registries in 8.0 Å views; the footer keys both species by layer. “Above” identifies the partner site over the dashed vacancy circle. Red rings mark three defect-layer N neighbors: partner B covers them in AB/AA′, partner N in AA/A′B. In this top view, an atom in the partner layer can appear inside the dashed circle marking the vacancy. $d$ is the mean layer separation. (c) Sheet normal $c$, principal axis $z'$, enlarged tilt $\beta$, and $d$. (d) Schematic spin-1 transitions at $D \pm E$, with $E$ enlarged and bars offset laterally. Comb: multiplicities for three equivalent $^{14}N$ nuclei, not simulated spectra. (e) Ten shared P/AP shifts on a 6×6 candidate grid, in fractional $(s_1, s_2)$ of the 60° lattice basis. Symbols denote site symmetry; paired labels name P/AP registries.

### Differences and empirical convergence margins

We distinguish a bilayer–monolayer offset from a bilayer registry contrast:

$$\Delta D(s) = D_{\mathrm{bi}}(s) - D_{\mathrm{mono}}, K(s, s') = D_{\mathrm{bi}}(s) - D_{\mathrm{bi}}(s'). \tag{3}$$

Although common errors may cancel in contrasts, we do not assume full cancellation. Matched-run changes with cutoff, $k$ mesh, tensor reproducibility, symmetry residual, relaxation constraint and path combine in quadrature as $Q$. Including the $6 \times 6$–$8 \times 8$ change gives

$$C = \sqrt{Q^2 + \Delta_{\mathrm{cell}}^2}, C_{\mathrm{max}} = \sqrt{Q^2 + \max_{\mathrm{class}} |\Delta_{\mathrm{cell}}|^2}, \tag{4}$$

with separate classes for offsets and contrasts (Table I). The operational margins $3Q$, $3C$ and $3C_{\mathrm{max}}$ combine measured changes rather than standard deviations. They are neither confidence intervals nor complete error bounds. We chose the factor of three and several tests beforehand and the quadrature combination afterward. The margins omit HSE06 changes.

Table I. Measured changes and empirical margins, combined before rounding (SI Sec. S2). Shading marks derived quantities. AA′ cutoff/k-mesh changes transfer to contrasts; HSE06 uses fixed PBE geometries. Contrast $3C_{\max}$ is set by A′B−AB′ (domed 8×8 A′B, SCF-flagged AB′); excluding domed endpoints yields 11.72 MHz. Offset $3C_{\max}$ is set by BA. Structural-path uncertainty remains unbounded.

| Test or quantity | Offset (MHz) | Contrast (MHz) |
| --- | ---: | ---: |
| Numerical reproducibility | <0.01 | <0.01 |
| Plane-wave cutoff | 0.09 | 0.09 |
| k-point sampling | 0.52 | 0.52 |
| Threefold residual | 0.27 | 0.27 |
| Relaxation path | 1.62 | 1.62 |
| Relaxation constraint | 2.33 | 0.03 |
| $Q$ | 2.90 | 1.72 |
| $3Q$ | 8.70 | 5.17 |
| Cell size: 8×8 − 6×6 | −4.23 to +6.50 | −9.68 to +3.51 |
| HSE06 − PBE change | +8.41 to +11.63 | +1.19 to +3.22 |
| $3C_{\max}$ | 21.36 | 29.49 |

For contrasts, $3Q = 5.17$ MHz and $3C_{\max} = 29.49$ MHz; Table II gives $3C$ for each contrast. Twisted comparisons inherit an aligned analogue’s margin, or the class maximum, without independently bounding twist-specific errors. The 1.62 MHz path term comes from event-free, symmetry-constrained 21.79° references and does not cover all observed structural sensitivity.

### Ensemble model

A two-shell, $C_{3v}$-covariant Fourier expansion fits the $6 \times 6$ offset tensors. For each orientation, the fit uses 32 symmetry-independent component values across ten registries to determine twelve Fourier coefficients (SI Sec. S7). Rigid or continuum-relaxed moirés [41,42] use a three-shell Fourier fit to the stacking energy [43] and assumed elastic constants, with literature alternatives tested [44,45]. The model covers 0.5–7.9°; its minimum 18 Å period assumes a 6 Å defect extent, not a demonstrated asymptotic boundary. Higher-angle evaluations are extrapolations.

For each orientation and angle, we add the computed shifts at 64 sites to experimental $D = 3480$ MHz and $^{14}N$ hyperfine tensors [1,20,46]. The operating point is 50 mT along $c$, 300 K and $10^{11}$ defects $cm^{-2}$. Continuous-wave (CW) ODMR, single-quantum (SQ) and double-quantum (DQ) Ramsey sensitivities are divided by a reference with $\Delta D = \Delta A = 0$ and identical readout; ratios above one are worse. Each site’s Hamiltonian is diagonalized; Ramsey weights use nuclear-state overlaps projected onto assigned electronic manifolds. SI Sec. S7 specifies this construction and the noise/readout assumptions, including inhomogeneous dephasing in SQ but not DQ.

## 3 Registry dependence and structural relaxation

The DFT contrast magnitude between $6 \times 6$ AA and AA′ is 25.40 MHz (Fig. 2, symbols). The registry-map fit has multiplicity-weighted, orbit-held-out RMS errors of 1.50/0.84 MHz (P/AP; SI Sec. S7, Fig. S4). Named-site errors reach 1.90 MHz in-sample and 2.98 MHz held out; named-registry comparisons use DFT directly.

Across both PBE-D3 cell sizes and the fixed-geometry HSE06 tests, AB−AA, BA−AA and AA′−AA retain their signs and exceed their own margins. AB′−AA′ does so at both PBE-D3 cell sizes (HSE06 untested). All four fall below the 29.49 MHz class maximum (Table II), so their stability depends on contrast-specific margins.

Table II. Same-cell principal-$D$ contrasts and own empirical $3C$ margins (MHz). PBE denotes PBE-D3; HSE06 uses PBE geometries; — means uncomputed. All rows share $3Q = 5.17$ and $3C_{\text{max}} = 29.49$ MHz. The 8×8 A′B endpoint is domed. † SCF-flagged relaxation at an endpoint (SI Sec. S8).

| Contrast | 6×6 PBE | 8×8 PBE | 6×6 HSE06 | Own margin |
| --- | ---: | ---: | ---: | ---: |
| AB − AA | 13.81 | 15.40† | 15.20 | 7.03 |
| BA − AA | 23.47 | 26.98 | 26.05 | 11.72 |
| BA − AB | 9.66 | 11.58† | 10.85 | 7.73 |
| AA′ − AA | 25.40 | 26.83 | 28.62 | 6.72 |
| AB′ − AA′ | −18.62 | −17.60† | — | 6.01 |
| A′B − AA′ | −22.16 | −30.81 | — | 26.48 |
| A′B − AB′ | −3.54 | −13.22† | — | 29.49 |

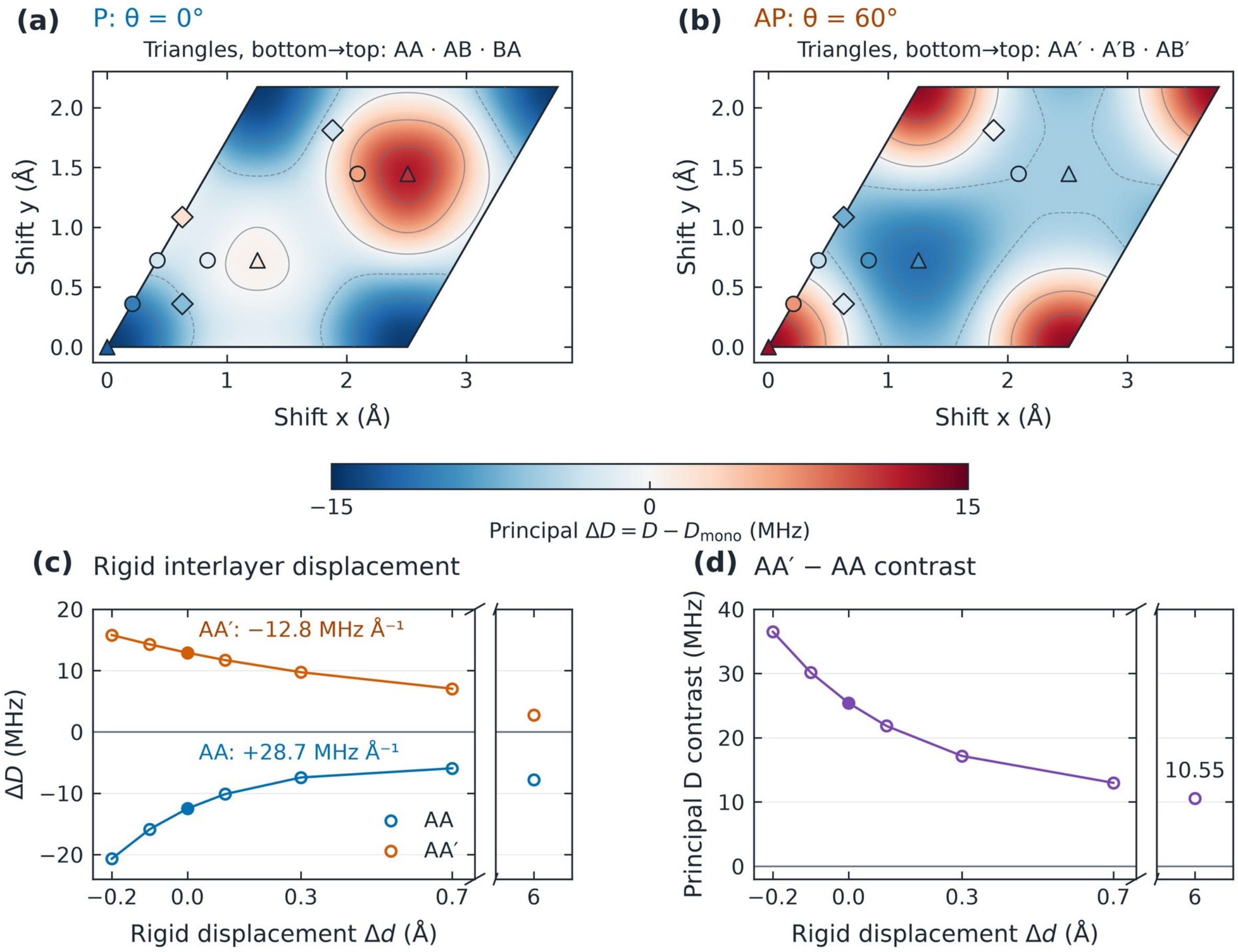

Figure 2. Principal $D$ in the 6×6 PBE-D3 baseline. (a,b) $\Delta D$ from the same-cell monolayer in P/AP shift cells. Symbol fills show DFT $\Delta D$; backgrounds use fitted-tensor eigenvalues on the same color scale. Shapes mark the 20 registries: triangles, threefold; diamonds, $C_s$; circles, $C_1$. Named triangles are keyed from bottom to top. Dashed/solid contours mark negative/nonnegative values. (c) Rigid displacement $\Delta d$ from separately relaxed AA/AA′ structures: open and filled points denote frozen and relaxed structures, respectively; lines join computed values. Central slopes are +28.7 and −12.8 MHz $Å^{-1}$. (d) AA′−AA contrast at equal $\Delta d$; the 6 Å point uses a broken axis.

For the frozen production endpoints, sixteen undomed contrasts have $8 \times 8 / 6 \times 6$ ratios of 0.841–1.198; four HSE06-tested contrasts change by 10–13%. Domed $8 \times 8$ endpoints ($b > 0.10$ Å; SI Sec. S4) break this pattern: A′B−AA′ changes from $-22.16$ to $-30.81$ MHz, A′B−AB′ from $-3.54$ to $-13.22$ MHz, and P $(0,1/6)$−AA from $+2.20$ to $-4.99$ MHz.

At P $(0,1/6)$ and A′B, the vacancy-neighbor N height above a 4–7 Å defect-layer annulus reaches $b \approx 0.14$ Å toward the partner layer (SI Fig. S1). Along the sampled P path, energy decreases and $D$ falls by 9.30 MHz. Its association with mean N–N distance (SI Fig. S7(b)) does not separate the coupled coordinates’ contributions.

Domed-start $6 \times 6$ AA and AB relaxations met the force criterion with energy and $D$ changes relative to production of +0.38 meV and −3.69 MHz (AA), and −1.06 meV and −1.47 MHz (AB). AA relaxed toward its retained lower-energy production geometry. AB ended undomed. Its energy decrease exceeded the 0.5 meV threshold and triggered a sensitivity check. We retained the production AB reference and report the alternative endpoint separately (SI Sec. S4.1). Force acceptance and meV energy agreement therefore do not ensure MHz spin convergence.

Replacing the 1.62 MHz path term post hoc with the measured 3.69 MHz AA spread raises the AB−AA margin from 7.03 to about 12.2 MHz; its 13.81 MHz $6 \times 6$ contrast gives a contrast-to-margin ratio of 1.13. This scenario tests sensitivity to the assumed path term without replacing the original margins or bounding all errors (SI Sec. S2).

Twelve fixed-geometry 6×6 PBE-D3 calculations test how each registry contrast depends on the relaxed defect layer and its partner (SI Sec. S4.1). Removing the partner while holding the bilayer-relaxed defect layer fixed changes AB−AA from +13.81 to +13.62 MHz and reverses BA−AB from +9.66 to −4.97 MHz. Keeping the partner and using the same monolayer-relaxed defect layer in each bilayer gives −0.52 MHz for AB−AA and +14.85 MHz for BA−AB. In the alternative construction order, the larger term of each pair retains its sign and the small AB−AA term reverses. The constructions share inputs, and the partner retains its registry-dependent corrugation and mean separation. These comparisons therefore cannot assign a fraction of either contrast to a single mechanism. Their cell-size, functional and thermal dependence remains untested.

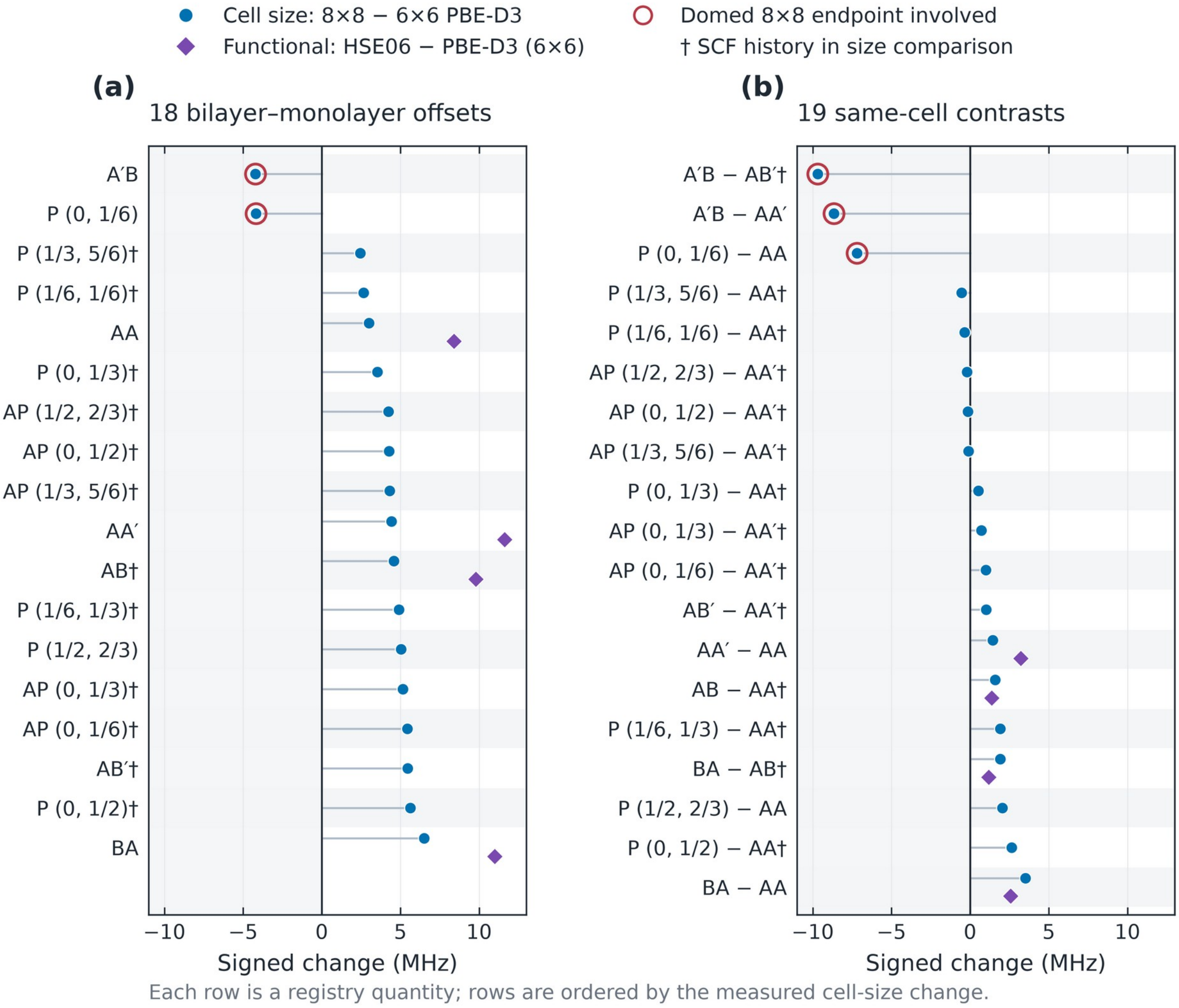

Figure 3. Cell-size and functional changes relative to 6×6 PBE-D3. (a) All 18 completed bilayer–monolayer offsets; (b) all 19 completed same-cell contrasts. Blue circles show 8×8 minus 6×6 PBE-D3; purple diamonds show the available HSE06 minus PBE-D3 changes at fixed 6×6 geometries. Red rings mark a domed 8×8 endpoint; † marks an SCF-flagged relaxation history in the cell-size comparison. Both panels use the same signed-change scale, with zero denoting no change. Registry rows are ranked by the measured cell-size change; vertical order and small within-row separation are categorical, not a fitted trend. Two unfinished AP nodes are omitted. Empirical margins and absolute contrasts are given in Tables I–II.

Offsets are less stable (Fig. 3): sixteen increase by 2.46–6.50 MHz with cell size, the two domed cases decrease by 4.19 and 4.23 MHz, and HSE06 raises four tested offsets by 8.41–11.63 MHz. The largest cell-size change, 6.50 MHz, exceeds the preselected 5.08 MHz trigger for replacing the model map with $8 \times 8$ data. We deviate from that rule: the $8 \times 8$ AA offset tensor exceeds the fit’s symmetry-invariance limit (0.54 versus 0.25 MHz; SI Sec. S2), both orientation subsets contain a domed node, and two AP nodes were unfinished at the 5 November freeze. The ensemble retains the $6 \times 6$ map with unresolved cell-size uncertainty (SI Sec. S4). A post hoc N–N distance fit describes the spread of cell-size shifts, without correcting them (SI Sec. S9, Fig. S7(a)).

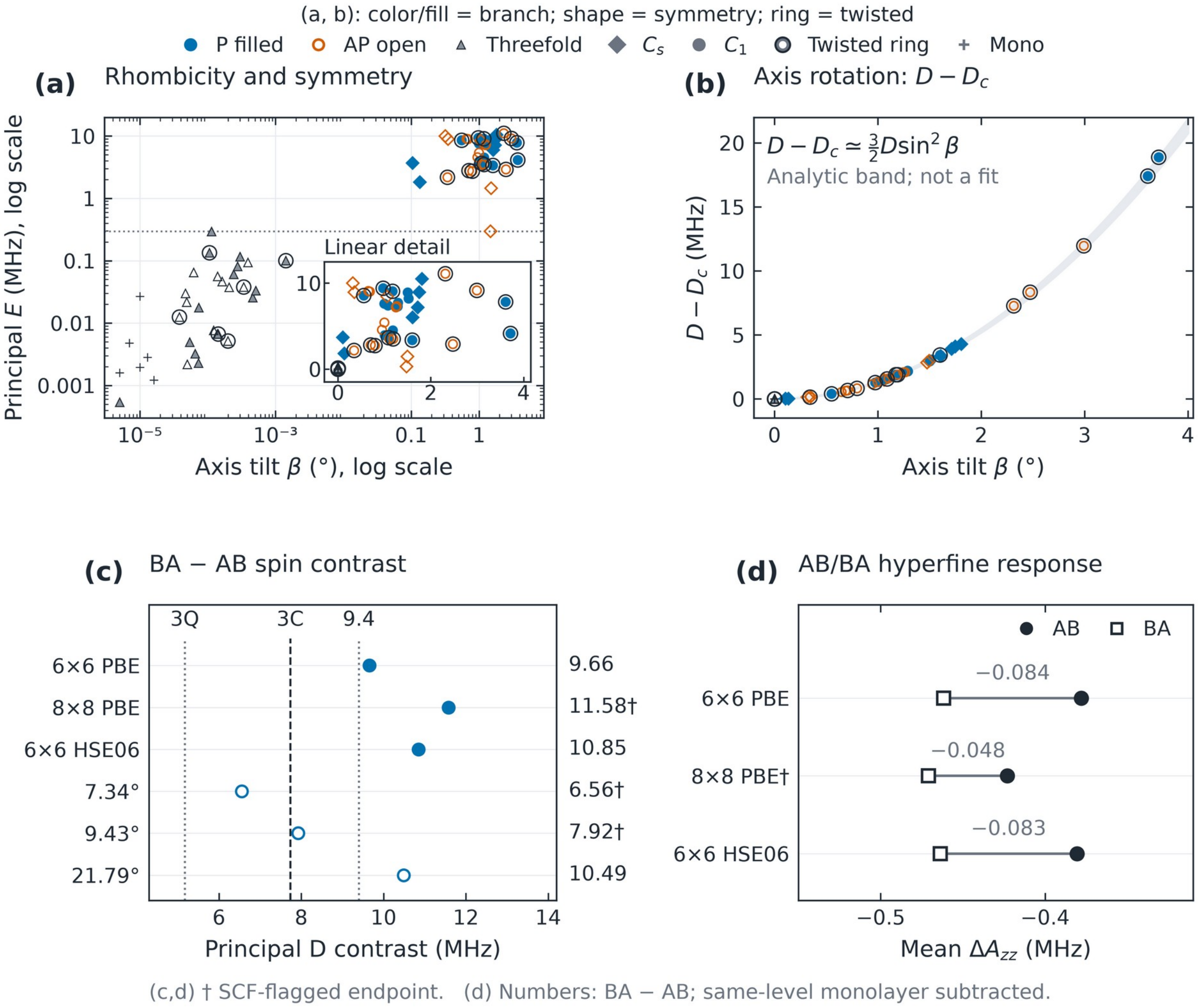

Figure 4. Symmetry, axis rotation and the AB/BA response. (a,b) All 73 production/reference rows: 33 threefold (including six monolayers) and 40 lower-symmetry. Filled/open symbols denote P/AP; shapes denote symmetry, outer rings twisted structures. Threefold bilayers and monolayer + symbols are gray. (a) Logarithmic axes resolve near-zero residuals; the inset shows the same points on linear axes. The largest threefold $E$ (dotted line, 0.293 MHz) nearly equals the smallest lower-symmetry $E$ (0.298 MHz), leaving no robust gap. (b) All 33 threefold rows coincide visually near the origin. The analytic band spans $(3/2) D \sin^2 \beta$ over the low-symmetry $D$ range, neglecting the small $E$ correction; it is not a regression. (c) Principal-$D$ BA−AB contrasts: filled/open circles denote aligned/twisted cells. At 21.79°, lab-frame $D_c$ gives −6.52 MHz versus +10.49 MHz shown. Lines mark empirical $3Q = 5.17$, aligned own $3C = 7.73$ and the preselected 9.4 MHz comparison scale; none is a confidence interval or validated detection limit. In (c,d), † marks an SCF-flagged endpoint; structural-path sensitivity is discussed in Secs. 3–4. (d) Core-corrected mean $\Delta A_{zz}$ of the three vacancy-neighbor $^{14}N$ atoms relative to the matching monolayer. Paired filled circles/open squares denote AB/BA; numbers give BA−AB (MHz).

## 4 Site symmetry and the BA−AB contrast

Threefold symmetry requires $E = 0$ and $z' \parallel c$; lower symmetry permits anisotropy and tilt. Among 73 production/reference rows (Fig. 4), the 33 threefold rows have residual-$E$ and tilt maxima of 0.293 MHz and 0.00142°. Lower-symmetry $E$ starts at 0.298 MHz, reaching 10.502 MHz in aligned cells and 11.106 MHz in twisted cells (SI Sec. S3.2, Table S6). This near-overlap prevents identifying symmetry from a presumed gap in $E$; permitted anisotropy need not be experimentally resolvable. Low-symmetry sites also lack the threefold check that exposed alternative electronic solutions, leaving that uncertainty unquantified.

For twelve lower-symmetry registries tested in both cell sizes, changes stay within 1.87 MHz in $E$ and 0.17° in tilt, with functional and path sensitivity still untested. The maximum $D - D_c$ is 4.28 MHz in aligned cells and 18.89 MHz in twisted cells: a fixed-field spectrum requires the full tensor.

For a lower-layer vacancy, aligned AB and BA preserve the threefold axis. The axial splitting is higher in BA than in AB by 9.66, 11.58 and 10.85 MHz at $6 \times 6$ PBE-D3, $8 \times 8$ PBE-D3 and $6 \times 6$ HSE06, respectively, above its own 7.73 MHz margin but below the 29.49 MHz class maximum. Transferring the measured AA spread as one path component per contrast raises the BA−AB margin to 12.60 MHz, above all three values; this transfer is unmeasured (SI Sec. S2). The vacancy sits beneath a hollow in AB and beneath nitrogen in BA. Exchanging the defect layer by reflection reverses the predicted sign. Equal layer populations can cancel the mean shift while retaining broadening. Polarization and spin contrast are correlated across registries, but causation is not established.

Hyperfine shifts are smaller [Fig. 4(d)]: mean $\Delta A_{zz}$ spans $-0.70$ to $-0.38$ MHz across 55 accepted PBE bilayer–monolayer pairs, and $-0.10$ to $+0.15$ MHz for seventeen twisted sites against aligned references. For comparison, the model’s nominal hyperfine spacing is 47 MHz, taken from experiment. The most negative bilayer–monolayer shifts occur in the domed structures. Resolving AB/BA requires controlled layer assignment and sufficient spectral precision.

## 5 Explicitly twisted cells

Principal BA−AB contrasts are 6.56, 7.92 and 10.49 MHz at 7.34°, 9.43° and 21.79° [Fig. 4(c)]; the first falls below its inherited 7.73 MHz margin.

At the two smaller departures from alignment, AP AB′- and A′B-type contrasts against aligned AA′ agree with $6 \times 6$ values within 0.84 MHz. A′B lies 7.8–8.0 MHz from the domed $8 \times 8$ value; its 26.48 MHz margin includes the same 8.66 MHz size change and provides no independent validation. P shortfalls from aligned contrasts are 2.57–5.89 MHz using same-cell AA-type sites, or 5.08 and 6.82 MHz using aligned AA at 9.43° (the 7.34° aligned AA reference remains held). Two of these shortfalls exceed $3Q = 5.17$ MHz but lie within cell-size-inclusive margins.

For the frozen aligned references, the 21.79° P AB−AA and AP AB′−AA′ site–site contrasts depart from aligned named-registry values by −8.42 and +7.12 MHz, beyond inherited 7.03 and 6.01 MHz margins. Using the lower-energy aligned AB structure changes the uncorrected parallel AB−AA departure from −8.42 to −6.95 MHz, just inside the same 7.03 MHz margin (SI Sec. S4.1). With the original aligned references, local-registry corrections reduce the departures to −5.41 and +6.26 MHz, leaving only AP outside its margin (SI Sec. S6). Figure 5(c) instead plots site–reference contrasts, which differ by the AA/AA′ baseline shifts in Fig. 5(d). Registry mismatch and the missing monolayer reference prevent isolating a twist effect at fixed registry. Tilt also matters: BA-type minus AA-type is $+15.88\,\text{MHz}$ in $D$ but $-3.01$ MHz in $D_c$.

Only six of twenty validated twisted sites lie within the map’s multiplicity-weighted cross-validation band for principal $\Delta D$ (SI Fig. S4). Against $8 \times 8$, the largest residual magnitude exceeds the offset $3Q$ margin (SI Sec. S6). The map’s cross-validation error understates its predictive uncertainty for twisted cells. SCF-history flags affect 18 of 19 production relaxations at 7.34°/9.43° (all but the 9.43° monolayer), and none at 21.79°.

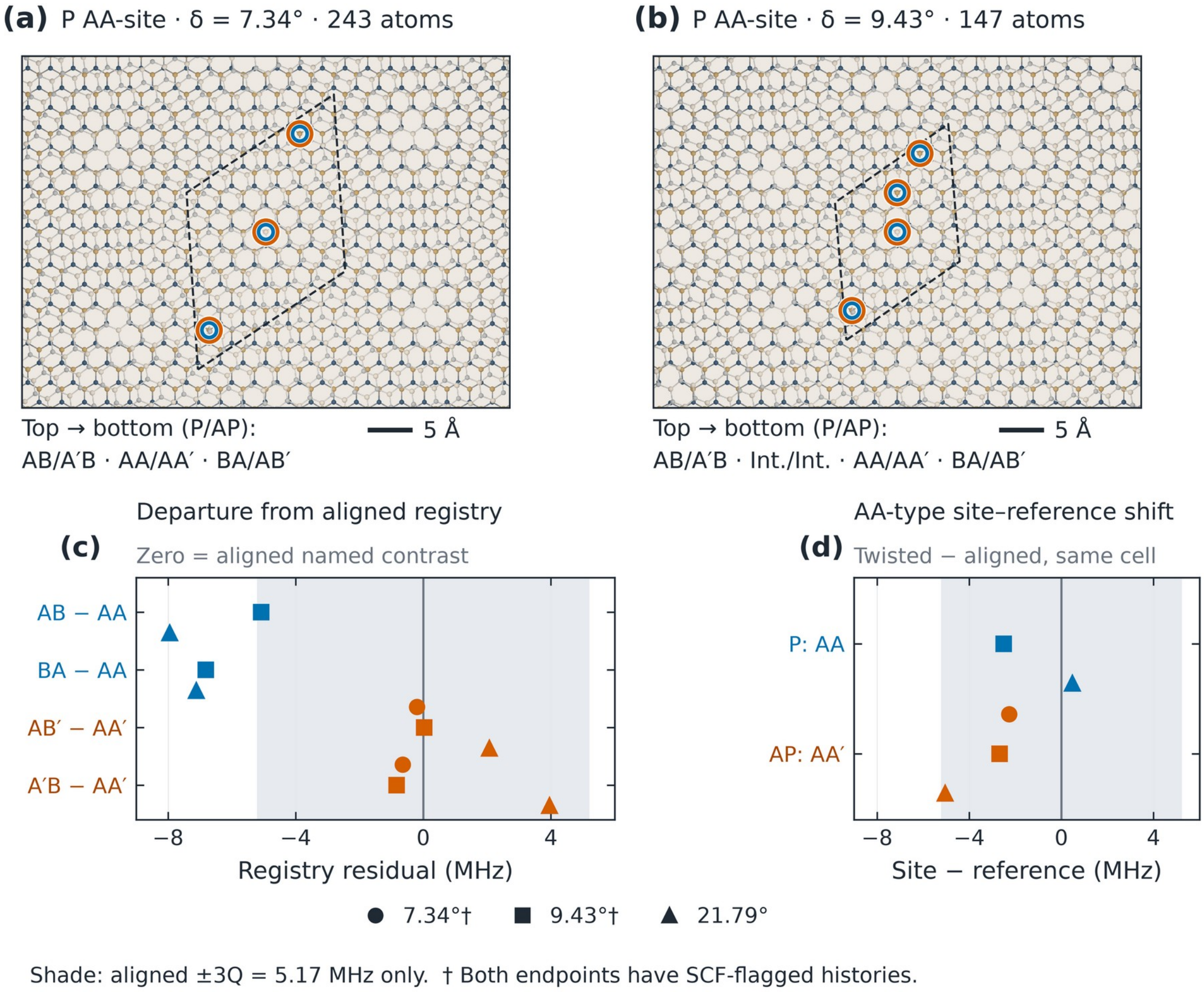

Figure 5. Twisted cells test the local-registry approximation. (a,b) Accepted P AA-site structures at $\delta$ = 7.34° and 9.43° at one scale; the darker lower layer’s vacancy lies beneath the upper-layer B atom inside the central AA/AA′ ring. Inner blue/outer orange rings mark corresponding P/AP sites; external keys list these pairs from top to bottom. Int. denotes an intermediate registry. Dashed outlines mark supercells. (c) Site-minus-aligned-reference contrasts after subtracting named 6×6 PBE counterparts; zero is the aligned named-registry contrast. (d) Twisted AA/AA′-type sites minus same-cell aligned references; these finite cells do not isolate an angle-only effect. Blue/orange denote P/AP; circles, squares and triangles denote 7.34°, 9.43° and 21.79°. Shading marks the aligned empirical $\pm 3Q$ band ($3Q = 5.17$ MHz), excluding cell-size uncertainty. Comparisons that depend on the held 7.34° P reference are omitted. AP agreement within 0.84 MHz at 7.34°/9.43° uses the 6×6 reference; domed 8×8 A′B instead gives +7.8 to +8.0 MHz. All plotted 7.34°/9.43° comparisons (†) have SCF-flagged histories at both endpoints, with unquantified structural-path uncertainty (SI Sec. S8).

## 6 Moiré ensembles and ODMR

The ensemble model uses equal spatial weights, not thermodynamic defect populations: BA is 106.9 meV above AB per defective $6 \times 6$ PBE-D3 cell. The ensemble predictions in Fig. 6 inherit the offset and structural uncertainty of the $6 \times 6$ tensor map.

A rigid moiré samples all displacements uniformly, so its exact tensor distribution is angle-independent. Principal mean offsets are $-2.32$ MHz (P) and $-2.83$ MHz (AP); reconstruction changes them to $+3.27$ and $+3.67$ MHz at 0.5°. These baseline means fall below the preselected 9.4 MHz comparison scale, one fifth of the nominal hyperfine spacing (47 MHz; SI Sec. S7). Cell-size and functional changes of the underlying offsets can alter the monolayer-referenced interpretation.

The rigid lower-resonance comb broadens by 4.8–6.9 MHz over the 133.0 MHz reference FWHM; its angle dependence comes from finite 64-site sampling. Relaxed AP adds 16.20 MHz at 0.5°. A reference line has FWHM 31.74 MHz; the nominal hyperfine spacing is 47 MHz. The 1.84–6.12 MHz residual RMS values in SI Sec. S6 are comparable to rigid broadening, so map transferability remains a limitation. Layer-normal orientational disorder has also been linked to ESR broadening [47] and is not sampled here.

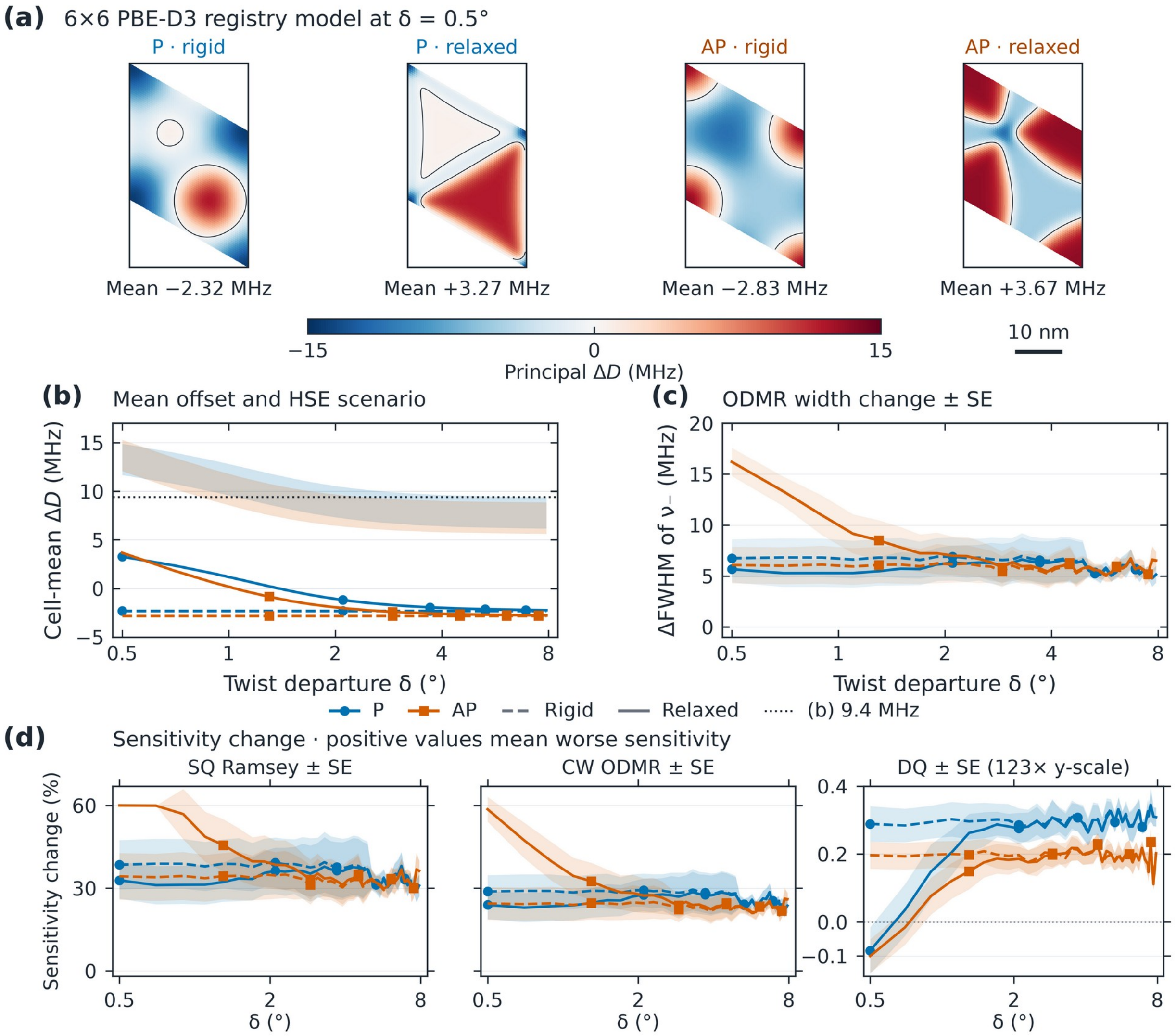

Figure 6. Conditional ensemble predictions from the 6×6 PBE-D3 registry model. (a) Rigid/relaxed P/AP principal-$\Delta D$ maps at $\delta$ = 0.5°, with axial $D_{\text{ref}} = 3480$ MHz. Means appear below; black contours mark zero. (b) Cell-mean $\Delta D$. A sensitivity scenario adds +8.41–11.63 MHz—the range of four paired HSE06−PBE offset changes—to relaxed means only, leaving the tensor map unchanged. (c) $\nu_-$ multiplet-FWHM change with jackknife standard-error shading. (d) SQ Ramsey, CW ODMR and DQ Ramsey sensitivity changes, $100(\eta/\eta_{\text{ref}} - 1)\%$. Positive values mean poorer sensitivity. SQ/CW share a scale; DQ is expanded approximately 123×. All three bands show ±1 paired ratio jackknife standard error, excluding map and structural-path uncertainty. All 64-site spectra use 300 K, $10^{11}$ $cm^{-2}$ and 50 mT; the $\Delta D = \Delta A = 0$ reference uses identical sites, noise and readout. Curves connect sampled angles without smoothing. Sparse circles/squares denote P/AP; dashed/solid lines denote rigid/relaxed structures. Inhomogeneous broadening is assumed in SQ and excluded from DQ, with extrinsic $E = 0$; DQ cancellation is partly imposed.

At fixed readout, SQ sensitivity ratios are 1.29–1.39 for rigid moirés and reach 1.60 for relaxed AP. The largest penalty accompanies a Ramsey optimum switch from the hyperfine revival near 21 ns to approximately 2.25 ns. Post hoc registry-orbit deletion at 0.9° switches the relaxed AP optimum but preserves the SQ penalty (SI Sec. S7). CW ratios span approximately 1.20–1.59. At 0.5° and $10^{13}$ $cm^{-2}$, the modeled SQ penalty disappears and the relaxed CW penalty falls to 1.6–3.6% (SI Fig. S5(b,c)), following the assumed density-dependent noise.

At the baseline operating point, DQ stays within 0.4% of reference, partly because axial $D$ cancels to leading order for a field along $c$ [48]. Its protection also assumes zero extrinsic $E$ and excludes strain/charge inhomogeneity from DQ dephasing [6,49]. Transverse or field-like disorder could weaken it. Post hoc tests at 0.5°, 0.7° and 0.9° with first-shell $^{14}N$ quadrupoles preserve the SQ penalty and near-reference DQ response. At relaxed AP 0.9°, all eight jackknife optima then fall on the revival branch (SI Sec. S7).

Deliberate reductions of $D$ by 2, 5 or 9 MHz at four AA-type map nodes, with transverse parameters fixed, test structural sensitivity rather than add DFT evidence. The 9 MHz scenario raises rigid P broadening to 10.61–17.19 MHz. In this scenario, the mean of principal $\Delta D$ over a moiré cell reaches its largest magnitude, 4.58 MHz, in rigid AP; the relaxed P mean and BA−AB contrast change much less. An uncalibrated strain-coupled variant is excluded from spectra/sensitivities. The zero-offset control reproduces the reference numerically (SI Sec. S7).

## 7 Physical interpretation and limits

The calculated registry effect combines interlayer coupling with induced defect relaxation. A fixed-geometry separation scan gives opposite initial $D$ slopes at AA and AA′: $+28.7$ and $-12.8$ MHz Å$^{-1}$ [Fig. 2(c,d)]. Increasing the separation by 6 Å leaves 10.55 MHz (42%) of their initial 25.40 MHz contrast. The retained bilayer geometry can preserve a structural contribution; this residual does not separate mechanisms. A constrained energy surface with vibrational or molecular-dynamics sampling is needed to determine the soft coordinate’s thermal average and temperature-dependent spin tensor.

Two cell sizes do not bound the infinite-cell error: they change image separation (15.05 and 20.07 Å in $6 \times 6$ and $8 \times 8$) and effective Brillouin-zone sampling, since primitive $K$ folds to $\Gamma$ in $6 \times 6$ but not $8 \times 8$. The attempted 35 Å statics reached alternative electronic states, leaving vacuum-height convergence unresolved. Registry-dependent spin contamination [50] is untested; HSE06 covers only four fixed-geometry bilayers, excluding domed and twisted cases. Together with the path sensitivity, these gaps preclude absolute MHz accuracy or attribution to charge transfer, hybridization or polarization.

The ensemble extension assumes transferability of the aligned map, finite position sampling and fixed optical readout. Emission has been correlated with local deformation [51], further limiting fixed-readout predictions. PBE-D3 puts pristine AB/BA slightly below AA′, opposite to local-MP2 [52]; alternative dispersion treatments can improve stacking energies [53]. Reconstruction uses within-orientation energy differences, whose accuracy still matters. Elastic alternatives and node perturbations test selected assumptions, not a complete uncertainty distribution. Measured strain shifts in thicker flakes reach tens of MHz [7]; registry tests therefore require controlled local strain and defect layer, with field-direction sweeps testing the full tensor.

## 8 Conclusions

Four undomed registry pairs referenced to AA or AA′ yield calculated $V_{\mathrm{B}}^{-}$ contrast magnitudes of 13.8–28.6 MHz across both PBE-D3 cell sizes and the available fixed-geometry HSE06 tests. The contrast signs persist, but the 29.49 MHz margin set by a domed endpoint and other path sensitivity limit quantitative claims. Threefold symmetry constrains transverse response; the 9.7–11.6 MHz BA−AB contrast offers a qualified layer-dependent test. Mean first-shell nitrogen $A_{zz}$ shifts are about 0.7 MHz or less. Explicit twisted cells do not isolate a separate twist effect. Ensemble broadening and SQ/CW penalties depend on map transferability and noise assumptions. Clean structural convergence, cell-size and functional checks of the new controls, and layer- and field-resolved measurements are the next tests.

## Acknowledgments

This work used Anvil at Purdue University [54] through ACCESS allocations MAT260089 and PHY260421. The ACCESS program [55] is supported by U.S. National Science Foundation grants 2138259, 2138286, 2138307, 2137603 and 2138296.

## Data availability

Supporting data and analysis code will be publicly available on Zenodo before submission (DOI: 10.5281/zenodo.24025002) [56].

## Author contributions

Theodore Scharlotta: investigation, formal analysis, data curation, visualization, and writing – original draft. Daniel Hashemi: conceptualization, methodology, supervision, resources, project administration, and writing – review & editing.

## Competing interests

The authors declare no competing interests.

## Supplemental Material

The Supplemental Material gives computational settings, acceptance rules, numerical and structural tests, HSE06 and twisted-cell comparisons, ensemble assumptions and platform checks. The companion data collection contains the 36 legacy Data Tables and dated N–N analyses, including held and rejected calculations.

## References

[1] A. Gottscholl, M. Kianinia, V. Soltamov, S. Orlinskii, G. Mamin, C. Bradac, C. Kasper, K. Krambrock, A. Sperlich, M. Toth, I. Aharonovich, and V. Dyakonov, Initialization and read-out of intrinsic spin defects in a van der Waals crystal at room temperature, Nat. Mater. **19**, 540 (2020).

[2] A. J. Healey, S. C. Scholten, T. Yang, J. A. Scott, G. J. Abrahams, I. O. Robertson, X. F. Hou, Y. F. Guo, S. Rahman, Y. Lu, M. Kianinia, I. Aharonovich, and J.-P. Tetienne, Quantum microscopy with van der Waals heterostructures, Nat. Phys. **19**, 87 (2023).

[3] A. Gottscholl, M. Diez, V. Soltamov, C. Kasper, D. Krauße, A. Sperlich, M. Kianinia, C. Bradac, I. Aharonovich, and V. Dyakonov, Spin defects in hBN as promising temperature, pressure and magnetic field quantum sensors, Nat. Commun. **12**, 4480 (2021).

[4] Z. Mu, J. Fraunié, A. Durand, S. Clément, A. Finco, J. Rouquette, A. Hadj-Azzem, N. Rougemaille, J. Coraux, J. Li, T. Poirier, J. H. Edgar, I. C. Gerber, X. Marie, B. Gil, G. Cassabois, C. Robert, and V. Jacques, Magnetic imaging under high pressure with a spin-based quantum sensor integrated in a van der Waals heterostructure, Nat. Commun. **16**, 8574 (2025).

[5] G. He, R. Gong, Z. Wang, Z. Liu, J. Hong, T. Zhang, A. L. Riofrio, Z. Rehfuss, M. Chen, C. Yao, T. Poirier, B. Ye, X. Wang, S. Ran, J. H. Edgar, S. Zhang, N. Y. Yao, and C. Zu, Probing stress and magnetism at high pressures with two-dimensional quantum sensors, Nat. Commun. **16**, 8162 (2025).

[6] P. Udvarhelyi, T. Clua-Provost, A. Durand, J. Li, J. H. Edgar, B. Gil, G. Cassabois, V. Jacques, and A. Gali, A planar defect spin sensor in a two-dimensional material susceptible to strain and electric fields, npj Comput. Mater. **9**, 150 (2023).

[7] Z. Mu, Z. Zhang, J. Fraunié, C. Robert, G. Seine, B. Gil, G. Cassabois, and V. Jacques, Spin defects in hexagonal boron nitride as 2D strain sensors, Adv. Funct. Mater. **36**, e30638 (2026).

[8] L. Li and M. Wu, Binary compound bilayer and multilayer with vertical polarizations: Two-dimensional ferroelectrics, multiferroics, and nanogenerators, ACS Nano **11**, 6382 (2017).

[9] K. Yasuda, X. Wang, K. Watanabe, T. Taniguchi, and P. Jarillo-Herrero, Stacking-engineered ferroelectricity in bilayer boron nitride, Science **372**, 1458 (2021).

[10] M. Vizner Stern, Y. Waschitz, W. Cao, I. Nevo, K. Watanabe, T. Taniguchi, E. Sela, M. Urbakh, O. Hod, and M. Ben Shalom, Interfacial ferroelectricity by van der Waals sliding, Science **372**, 1462 (2021).

[11] C. R. Woods, P. Ares, H. Nevison-Andrews, M. J. Holwill, R. Fabregas, F. Guinea, A. K. Geim, K. S. Novoselov, N. R. Walet, and L. Fumagalli, Charge-polarized interfacial superlattices in marginally twisted hexagonal boron nitride, Nat. Commun. **12**, 347 (2021).

[12] C. Su, F. Zhang, S. Kahn, B. Shevitski, J. Jiang, C. Dai, A. Ungar, J.-H. Park, K. Watanabe, T. Taniguchi, J. Kong, Z. Tang, W. Zhang, F. Wang, M. Crommie, S. G. Louie, S. Aloni, and A. Zettl, Tuning colour centres at a twisted hexagonal boron nitride interface, Nat. Mater. **21**, 896 (2022).

[13] A. Gale, S. Lee, S. Park, E. Williams, H. Z. J. Zeng, J. Liddle-Wesolowski, Y. D. Kim, M. Toth, T. Low, and I. Aharonovich, Twist-controlled modulation of quantum emitters in hexagonal boron nitride, Sci. Adv. **12**, eaec0101 (2026).

[14] S. Li, A. Pershin, P. Li, and A. Gali, Exceptionally strong coupling of defect emission in hexagonal boron nitride to stacking sequences, npj 2D Mater. Appl. **8**, 16 (2024).

[15] L. Shen, D. Xiao, and T. Cao, Proximity-induced exchange interaction: A new pathway for quantum sensing using spin centers in hexagonal boron nitride, J. Phys. Chem. Lett. **15**, 4359 (2024).

[16] V. Ivády, G. Barcza, G. Thiering, S. Li, H. Hamdi, J.-P. Chou, Ö. Legeza, and A. Gali, Ab initio theory of the negatively charged boron vacancy qubit in hexagonal boron nitride, npj Comput. Mater. **6**, 41 (2020).

[17] N. Estaji, I. Abdolhosseini Sarsari, G. Thiering, and A. Gali, Spin-phonon relaxation of boron vacancy centers in two-dimensional boron nitride polytypes, Phys. Rev. B **112**, L201407 (2025).

[18] A. Gale, M. Kianinia, J. Horder, C. Tweedie, M. Singhal, D. Scognamiglio, J. Qi, K. Liu, C. Verdi, I. Aharonovich, and M. Toth, Quantum emitters in rhombohedral boron nitride, Adv. Opt. Mater. **13**, e00593 (2025).

[19] N. Estaji, I. Abdolhosseini Sarsari, G. Thiering, and A. Gali, Enhanced emission from boron-vacancy center in rhombohedral boron nitride, Commun. Phys. 10.1038/s42005-026-02862-7 (2026).

[20] A. Durand, T. Clua-Provost, F. Fabre, P. Kumar, J. Li, J. H. Edgar, P. Udvarhelyi, A. Gali, X. Marie, C. Robert, J. M. Gérard, B. Gil, G. Cassabois, and V. Jacques, Optically active spin defects in few-layer thick hexagonal boron nitride, Phys. Rev. Lett. **131**, 116902 (2023).

[21] Z. Benedek, Á. Ganyecz, O. Bulancea-Lindvall, G. Barcza, and V. Ivády, Accurate description of the electronic states of the $V_{\mathrm{B}}^{-}$ center in hBN by wavefunction theory, arXiv:2605.04283v2 (2026).

[22] J. M. Florez and E. Suárez Morell, Tuning boron-vacancy qubit coherence through layer number in hBN, arXiv:2609.01812 (2026).

[23] B. Kim, S. A. A. Ghorashi, and A. M. Rappe, Defect-controlled multiferroicity via stacking control in nonmagnetic van der Waals bilayers, arXiv:2608.07666 (2026).

[24] G. Kresse and J. Furthmüller, Efficient iterative schemes for *ab initio* total-energy calculations using a plane-wave basis set, Phys. Rev. B **54**, 11169 (1996).

[25] G. Kresse and J. Furthmüller, Efficiency of ab-initio total energy calculations for metals and semiconductors using a plane-wave basis set, Comput. Mater. Sci. **6**, 15 (1996).

[26] P. E. Blöchl, Projector augmented-wave method, Phys. Rev. B **50**, 17953 (1994).

[27] G. Kresse and D. Joubert, From ultrasoft pseudopotentials to the projector augmented-wave method, Phys. Rev. B **59**, 1758 (1999).

[28] J. P. Perdew, K. Burke, and M. Ernzerhof, Generalized gradient approximation made simple, Phys. Rev. Lett. **77**, 3865 (1996).

[29] S. Grimme, J. Antony, S. Ehrlich, and H. Krieg, A consistent and accurate *ab initio* parametrization of density functional dispersion correction (DFT-D) for the 94 elements H-Pu, J. Chem. Phys. **132**, 154104 (2010).

[30] S. Grimme, S. Ehrlich, and L. Goerigk, Effect of the damping function in dispersion corrected density functional theory, J. Comput. Chem. **32**, 1456 (2011).

[31] C. A. Rozzi, D. Varsano, A. Marini, E. K. U. Gross, and A. Rubio, Exact Coulomb cutoff technique for supercell calculations, Phys. Rev. B **73**, 205119 (2006).

[32] S. Ismail-Beigi, Truncation of periodic image interactions for confined systems, Phys. Rev. B **73**, 233103 (2006).

[33] T. Sohier, M. Calandra, and F. Mauri, Density functional perturbation theory for gated two-dimensional heterostructures: Theoretical developments and application to flexural phonons in graphene, Phys. Rev. B **96**, 075448 (2017).

[34] S. Vijay, M. Schlipf, H. Miranda, F. Karsai, M. Kaltak, M. Marsman, and G. Kresse, Efficient periodic density functional theory calculations of charged molecules and surfaces using Coulomb kernel truncation, Phys. Rev. B **112**, 045409 (2025).

[35] M. J. Rayson and P. R. Briddon, First principles method for the calculation of zero-field splitting tensors in periodic systems, Phys. Rev. B **77**, 035119 (2008).

[36] Z. Bodrog and A. Gali, The spin–spin zero-field splitting tensor in the projector-augmented-wave method, J. Phys.: Condens. Matter **26**, 015305 (2014).

[37] K. Szász, T. Hornos, M. Marsman, and A. Gali, Hyperfine coupling of point defects in semiconductors by hybrid density functional calculations: The role of core spin polarization, Phys. Rev. B **88**, 075202 (2013).

[38] J. Heyd, G. E. Scuseria, and M. Ernzerhof, Hybrid functionals based on a screened Coulomb potential, J. Chem. Phys. **118**, 8207 (2003).

[39] J. Heyd, G. E. Scuseria, and M. Ernzerhof, Erratum: “Hybrid functionals based on a screened Coulomb potential” [J. Chem. Phys. 118, 8207 (2003)], J. Chem. Phys. **124**, 219906 (2006).

[40] A. V. Krukau, O. A. Vydrov, A. F. Izmaylov, and G. E. Scuseria, Influence of the exchange screening parameter on the performance of screened hybrid functionals, J. Chem. Phys. **125**, 224106 (2006).

[41] N. N. T. Nam and M. Koshino, Lattice relaxation and energy band modulation in twisted bilayer graphene, Phys. Rev. B **96**, 075311 (2017).

[42] S. Carr, D. Massatt, S. B. Torrisi, P. Cazeaux, M. Luskin, and E. Kaxiras, Relaxation and domain formation in incommensurate two-dimensional heterostructures, Phys. Rev. B **98**, 224102 (2018).

[43] S. Zhou, J. Han, S. Dai, J. Sun, and D. J. Srolovitz, van der Waals bilayer energetics: Generalized stacking-fault energy of graphene, boron nitride, and graphene/boron nitride bilayers, Phys. Rev. B **92**, 155438 (2015).

[44] A. Falin, Q. Cai, E. J. G. Santos, D. Scullion, D. Qian, R. Zhang, Z. Yang, S. Huang, K. Watanabe, T. Taniguchi, M. R. Barnett, Y. Chen, R. S. Ruoff, and L. H. Li, Mechanical properties of atomically thin boron nitride and the role of interlayer interactions, Nat. Commun. **8**, 15815 (2017).

[45] Y. Du, N. Xu, X. Lin, and A.-P. Jauho, Moiré effects in graphene-hBN heterostructures, Phys. Rev. Research **2**, 043427 (2020).

[46] I. N. Gracheva, F. F. Murzakhanov, G. V. Mamin, M. A. Sadovnikova, B. F. Gabbasov, E. N. Mokhov, and M. R. Gafurov, Symmetry of the hyperfine and quadrupole interactions of boron vacancies in a hexagonal boron nitride, J. Phys. Chem. C **127**, 3634 (2023).

[47] F. F. Murzakhanov, B. V. Yavkin, G. V. Mamin, S. B. Orlinskii, I. E. Mumdzhi, I. N. Gracheva, B. F. Gabbasov, A. N. Smirnov, V. Yu. Davydov, and V. A. Soltamov, Creation of negatively charged boron vacancies in hexagonal boron nitride crystal by electron irradiation and mechanism of inhomogeneous broadening of boron vacancy-related spin resonance lines, Nanomaterials **11**, 1373 (2021).

[48] E. Bauch, C. A. Hart, J. M. Schloss, M. J. Turner, J. F. Barry, P. Kehayias, S. Singh, and R. L. Walsworth, Ultralong dephasing times in solid-state spin ensembles via quantum control, Phys. Rev. X **8**, 031025 (2018).

[49] A. Carbone, I. D. Breev, J. Figueiredo, S. Kretschmer, L. Geilen, A. Ben Mhenni, J. Arceri, A. V. Krasheninnikov, M. Wubs, A. W. Holleitner, A. Huck, C. Kastl, and N. Stenger, Quantifying the creation of negatively charged boron vacancies in He-ion irradiated hexagonal boron nitride, Phys. Rev. Materials **9**, 056203 (2025).

[50] T. Biktagirov, W. G. Schmidt, and U. Gerstmann, Spin decontamination for magnetic dipolar coupling calculations: Application to high-spin molecules and solid-state spin qubits, Phys. Rev. Research **2**, 022024(R) (2020).

[51] J. Geng, X. Zhou, N. Gross, S. Li, Y. T. Kong, J. Zhang, G. Bian, S. L. Ng, C.-I. Ho, A. Denisenko, R. Stöhr, R. Peng, J. Smet, and J. Wrachtrup, Deformation-driven enhancement of spin defect emission in hexagonal boron nitride, ACS Nano **20**, 3510 (2026).

[52] G. Constantinescu, A. Kuc, and T. Heine, Stacking in bulk and bilayer hexagonal boron nitride, Phys. Rev. Lett. **111**, 036104 (2013).

[53] S. A. Tawfik, T. Gould, C. Stampfl, and M. J. Ford, Evaluation of van der Waals density functionals for layered materials, Phys. Rev. Materials **2**, 034005 (2018).

[54] X. C. Song, P. Smith, R. Kalyanam, X. Zhu, E. Adams, K. Colby, P. Finnegan, E. Gough, E. Hillery, R. Irvine, A. Maji, and J. St. John, *Anvil – System Architecture and Experiences from Deployment and Early User Operations*, in *Practice and Experience in Advanced Research Computing (PEARC ’22)* (Association for Computing Machinery, New York, NY, USA, 2022), pp. 1–9.

[55] T. J. Boerner, S. Deems, T. R. Furlani, S. L. Knuth, and J. Towns, *ACCESS: Advancing Innovation: NSF’s Advanced Cyberinfrastructure Coordination Ecosystem: Services & Support*, in *Practice and Experience in Advanced Research Computing (PEARC ’23)* (ACM, New York, NY, USA, 2023), pp. 173–176.

[56] T. Scharlotta and D. Hashemi, Data for: Stacking-dependent spin tensors of boron vacancies in hexagonal boron nitride bilayers, Zenodo (2026), DOI: 10.5281/zenodo.24025002.

# Supplemental Material

**Stacking-dependent spin tensors of boron vacancies in hexagonal boron nitride bilayers**

Theodore Scharlotta and Daniel Hashemi

**Contents**

## S1. Computational details

For the primary analysis we used the dataset as it stood at 22:00 EST on 5 November 2026. It contained 103 validated tensor records, including 73 production and reference records and one held record. Two additional 8×8 registries were unfinished. We report later sensitivity tests and the twelve isolation calculations of 7 November separately (Sec. S4.1). Diagnostics from domed starting geometries also fall outside this dataset.

The companion data collection contains 36 tables (666 rows). Its guide gives units and provenance, and the indexes link the original Data Tables and later analyses by date. Printed Table S6 shares its companion’s number. Tables, figures and sections are numbered independently. Supporting data and analysis code will be publicly available on Zenodo before submission (DOI: 10.5281/zenodo.24025002).

### S1.1 Electronic structure and geometry

We used VASP 6.6.1 with the PAW_PBE B 06Sep2000 and N 08Apr2002 datasets and PBE-D3(BJ) [1–7]. Defect cells used a 550 eV cutoff, PREC=Accurate, LREAL=F, LASPH=T, Γ-only sampling, ISYM=0, Gaussian occupations of width 0.02 eV, and NELM=200. Electronic tolerances were $10^{-7}$ eV for relaxations and $10^{-8}$ eV for static calculations. For the tensors we enabled LDMATRIX, LHYPERFINE and LEFG. PBE used LHFCALC=T with zero exact exchange and IMIX=4. HSE06 used 25% exact exchange and 0.2 $Å^{-1}$ screening on fixed PBE-D3 geometries, without D3 [8–10]. Production static calculations normally started from CHGCAR (ICHARG=1). For 12 shifted distance-scan and two 700 eV cutoff calculations, we started from atomic charges (ICHARG=2). None used WAVECAR. Data Tables S1.1–S1.3 give the full settings.

We removed one B atom and added one electron to give $q=-1$ and $S=1$. Setting NUPDOWN=2 fixed the spin moment at 2 μB. All accepted defect slabs used $c=25$ Å and a compensating background. Two-dimensional Coulomb truncation removes electrostatic coupling between periodic images normal to the sheet [11–14]. In-plane images remain, and spin–spin dipolar tensor convergence requires a separate check. The $c=35$ Å tests failed our acceptance criteria, leaving height convergence unresolved.

A fit to the pristine bilayer gave $a_0=2.5085$ Å and an initial layer separation of $d_0=3.3595$ Å. Under the core5 constraint, the 24 defect-layer atoms within 4.7 Å of the vacancy could relax freely. All other atoms, including the partner layer, could move only along $z$. The usual force criterion was 0.003 eV $Å^{-1}$, with forces up to 1.05 times this value accepted. For 8×8 AA we used 0.01 eV $Å^{-1}$ (see Sec. S4 for the tighter continuation). The 6×6 map samples ten irreducible shifts in each parallel (P) or antiparallel (AP) branch. For the pristine generalized stacking fault energy (GSFE), we used 31 shifts per branch and an 18×18×1 mesh. Data Tables S1.5–S1.10 and S11(a,b) list the commensurate twisted cells and define their sites.

### S1.2 Tensor conventions and acceptance

The laboratory $x$ axis lies along $a_1$ and $z$ is normal to the sheet. We list the symmetric, traceless zero-field-splitting (ZFS) tensor components in the order $xx$, $yy$, $zz$, $xy$, $xz$, $yz$. The principal axis $z'$ belongs to the eigenvalue with the largest absolute value. In this frame, $D=3D_{z'z'}/2$, $E=(D_{x'x'}-D_{y'y'})/2\geq 0$. The tilt is $\mathrm{angle}(z',z)$. We report $D_c=3D_{zz}/2$ separately in the laboratory frame. For an offset, we subtract the same-cell monolayer value from the bilayer value. A contrast is the difference between bilayers calculated with the same settings and functional.

We matched the seven-decimal stdout contributions to the OUTCAR tensor with one least-squares scale factor, including VASP’s $S(2S-1)$ factor from the output moment. We required agreement within 0.002 MHz [15,16] and applied no spin decontamination. The primary hyperfine comparisons include core polarization through $A_{\mathrm{tot}} + A_{1c}$. VASP’s printed $A_{\mathrm{tot}}$ omits $A_{1c}$ [17], so we keep the conventions separate.

We required normal termination with the approved VASP build and convergence of the final self-consistent field (SCF) cycle. We verified the electron count, spin moment and finiteness of the tensor components. We also checked that the constrained coordinates and the registry had been preserved.

At threefold sites we flagged $\max(|D_{xx} - D_{yy}|, |D_{xy}|, |D_{xz}|, |D_{yz}|) > 0.002\,\mathrm{MHz}$ and rejected values above 0.5 MHz (PBE) or 1.0 MHz (HSE06). For the moment on the three neighboring N atoms, we flagged values below 1.2 μB and rejected those below 0.9 μB. A flag alone did not disqualify a result. We excluded VASP 6.5.1 after repeated tests gave inconsistent off-diagonal components. Low-symmetry sites rely on this build check because the threefold test does not apply. Data Table S1.11 gives the other criteria, and Sec. S8 discusses the SCF histories.

## S2. Numerical sensitivity and decision margins

Adding the six measured contributions in quadrature gives

$$Q^2 = r^2 + c^2 + k^2 + s^2 + t^2 + p^2,$$

where $(r, c, k, s, t) = (0.008533, 0.092558, 0.523, 0.268379, 1.616997)$ MHz are the contributions from the reproducibility, cutoff, k-mesh, threefold-symmetry and relaxation-path tests, respectively. The constraint term $p$ is 0.032978 MHz for contrasts and 2.331012 MHz for offsets, giving $3Q = 5.170074$ MHz and 8.696116 MHz, respectively. We compute $C = \sqrt{Q^2 + \Delta_{\mathrm{cell}}^2}$ for each quantity from its measured change between 6×6 and 8×8 cells. The largest $3C$ is 29.49 MHz for contrasts and 21.36 MHz for offsets. See tables/Table_S2_1.csv and tables/Table_S2_2.csv for the components and margin-test results.

These scales measure sensitivity to individual tests. Their correlations are unknown. We do not interpret these scales as standard deviations, confidence intervals or complete error bounds. We planned the cutoff, k-mesh, protocol and cell-size tests and the factor of three in advance. We added the threefold and path terms after measuring them and chose the $Q/C$ combination after seeing the results.

For the 6×6 AA′ offset we tested a single cutoff increase from 550 to 700 eV, which also changed the starting density, and a change from Γ-only to Γ-centered 2×2×1 sampling. Primitive-cell K folds to Γ in a 6×6 cell. We applied the resulting axial-$D$ changes to other quantities without establishing tensor convergence. The path term comes from event-free repeat relaxations of the 21.79° references with threefold symmetry held fixed. AA changed by +1.62 MHz and AA′ by +0.87 MHz. We used the AA value. Both $Q$ and $C$ exclude HSE06. Doming enters $C$ only through the two measured 8×8 endpoints. Other path uncertainties remain unquantified. The map test uses the largest absolute component of $\boldsymbol{R}\boldsymbol{T}\boldsymbol{R}^{\mathrm{T}} - \boldsymbol{T}$ over operations that preserve registry, where $\boldsymbol{T}$ is the bilayer-minus-monolayer tensor. For 8×8 AA this gives 0.54 MHz, above the 0.25 MHz map tolerance.

As a further test, we replaced the 1.617 MHz path term with the 3.69 MHz spread between AA endpoints. The AB−AA margin then rises to 12.2 MHz (6×6 contrast-to-margin ratio 1.13). Using the same spread for BA−AB gives a 12.60 MHz margin and ratios of 0.77 (PBE 6×6), 0.92 (PBE 8×8) and 0.86 (HSE06). This test assigns one path term per contrast without treating the endpoint errors as independent. We have no direct test of the transfer at AB or BA and retain the original definitions. The PBE monolayer value, $D = 2929.99$ MHz, falls below the experimental 3480 MHz. We therefore interpret only differences (Table_S2_3.csv).

# S3. Calculation scope and symmetry

## S3.1 Validated, held and excluded rows

Of the 103 records, 73 enter the production or reference set. The remainder include checks, held calculations and excluded diagnostic states. For 8×8 A′B we use the clean rerun after rejecting the first attempt. For 7.34° aligned AA we set an unconditional hold on 4 November at 17:30, before validating the clean rerun on 5 November at 14:45. We omit all comparisons that depend on it. A domed reference would mix geometry classes with undomed partners, and the earlier buckling test was inconclusive. None of the 13.17° cells reached the normal defect state, so we excluded them. The rejected 21.79° monolayer limits that family to same-cell bilayer differences. We use the repeats with symmetry held fixed to check path dependence. Data Tables S3–S5 and the companion indexes identify all calculations, including rejected attempts and unfinished runs.

## S3.2 Symmetry, hyperfine and separation

Table S6 groups the production and reference calculations by symmetry. Monolayers have $D_{3h}$ symmetry, aligned named registries and references have $C_{3v}$, and twisted AA/AA′ sites have $C_3$. Generic aligned sites on a mirror line have $C_s$ symmetry. Other generic or twisted sites have $C_1$. Threefold symmetry requires $E = 0$ and $z' \parallel c$. A mirror plane fixes one principal axis perpendicular to it. Data Table S6 gives the full classification. The largest threefold $E$ nearly equals the smallest low-symmetry value, leaving no reliable gap. Tilt away from the sheet normal contributes separately from rhombicity.

We reference hyperfine shifts to matched monolayers. The largest magnitude of the mean first-shell nitrogen $\Delta A_{zz}$ is about 0.70 MHz, at a domed endpoint. Data Tables S7(a,b) give both core conventions. S8(a,b) give the rigid separation scans and discuss the limits of inferring pressure at fixed geometry.

Table S6 (summary of companion Data Table S6). Principal-axis ranges for 73 production and reference records. The ranges exclude held and diagnostic calculations. $E$ denotes rhombic splitting, and tilt is measured from $c$. Nonzero threefold values are numerical residuals.

| Class | $E$ (MHz) | Tilt (°) | Rows |
| --- | --- | --- | --- |
| $D_{3h}$ | 0.001–0.027 | <0.0001 | 6 |
| $C_{3v}$ | 0.001–0.293 | 0.0000–0.0005 | 21 |
| $C_3$ | 0.005–0.134 | 0.0000–0.0014 | 6 |
| $C_s$ | 0.298–10.502 | 0.10–1.81 | 11 |
| $C_1$ | 2.182–11.106 | 0.34–3.72 | 29 |

# S4. Cell size and vacancy geometry

The largest change with cell size at a named registry, 6.50 MHz, exceeded both thresholds for switching to an 8×8 map (1 MHz and 5.08 MHz, or 20% of the 6×6 spread). We retained the 6×6 model, leaving the shift seen at 8×8 as an unresolved cell-size uncertainty. Eighteen of the twenty 8×8 registries were complete. The two missing points are AP. Changing cell size affects defect-image spacing, Γ-point folding and the relaxed geometry. All offsets share the −69.93 MHz monolayer shift. It cancels in bilayer contrasts, which change by −0.54 to +3.51 MHz for undomed pairs.

The dome height $b$ measures how far the three N atoms next to the vacancy rise, on average, above a 4–7 Å annulus in the defect layer (Fig. S1). Positive values point toward the other layer. We mark production structures with $b > 0.10$ Å as domed. The 8×8 endpoints reach +0.136 Å at A′B and +0.141 Å at P(0,1/6). Using the nearest image instead of the original componentwise fractional wrapping changes the tested 6×6 values by 0.00051–0.00163 Å. None crosses 0.10 Å.

The rule for including domed structures was separate from the unconditional reference hold in Sec. S3.1. At 17:30 on 4 November, before the deciding calculation, we set $D(\mathrm{A})-D(\mathrm{final})\geq 6.7$ MHz on the P(0,1/6) path, with $b=0.077$ Å at frame A. This is 75% of the 8.90 MHz gap between the registry’s −4.19 MHz size shift and the +4.71 MHz mean of eight undomed shifts available then. The measured +9.30 MHz qualified both domed structures. A′B had no separate frame test.

Two 6×6 AA endpoints met the force criterion yet differ by 3.69 MHz and 0.38 meV. The imposed-dome endpoint ($b=0.109$ Å, compared with 0.089 Å in production) lies higher in energy. We excluded it from production. Other minima and larger shifts along other paths remain possible. Tightening the 8×8 AA force criterion changes $D$ by −0.27 MHz and gives $b=0.0995$ Å. We kept the original AA result. Figure S2 and Table_S9.csv give all 18 offsets and 19 contrasts. The 8×8 map is incomplete.

### S4.1 Fixed-geometry tests of layer effects (7 November 2026)

We ran twelve fixed-geometry 6×6 PBE-D3 calculations for AA, AB, BA, AA′, A′B and AB′. In A1, we removed the neighboring layer and kept the defect layer in its relaxed bilayer geometry. In A2, we substituted the relaxed monolayer defect layer and shifted its neighbor rigidly along $z$ to preserve the mean separation, in-plane coordinates and corrugation. Both used the production settings, with the monolayer starting density for A1 and the corresponding bilayer density for A2. All twelve passed the specified checks. The three-N moment was at least 1.2 μB, and the threefold warning residuals of 0.00311–0.09795 MHz lay below the 0.5 MHz rejection threshold.

For the production contrast $K$ in Eq. (3) of the main text, we define $G=D_{\mathrm{A1}}(\boldsymbol{s})-D_{\mathrm{A1}}(\boldsymbol{s}')$, $X=D_{\mathrm{A2}}(\boldsymbol{s})-D_{\mathrm{A2}}(\boldsymbol{s}')$ and $N=K-G-X$. Including the complementary contributions $G'=K-X=G+N$ and $X'=K-G=X+N$ gives $K=G+X'$ in one order and $K=G'+X$ in the other. The simpler sum $K=G+X$ assumes additivity. Changing the order moves $X$ for AB−AA from −0.52 to +0.19 MHz and $G$ for AB′−AA′ from +0.80 to −0.24 MHz. For BA−AB, $|G|$ changes from 4.97 to 5.19 MHz. Across the seven contrasts, $N$ ranges from −1.07 to +1.11 MHz.

Using the contrast value of $p$ in Sec. S2 gives the prespecified, rounded scales $U_X=1.79$ MHz from $3\sqrt{Q^2-t^2}$ and $U_G=5.17$ MHz from $3Q$. Taking $U_K$ as the original $3C$ for each contrast gives $U_N=\sqrt{U_K^2+U_G^2+U_X^2}$. These empirical scales cannot be read as confidence intervals or exhaustive error bounds. We have not tested how well they transfer to these geometries. The terms are correlated because the calculations share geometries and settings. Thus $N$ measures the departure from additivity for a contrast. It cannot establish an absolute cross-term for either registry or serve as an independent check. Both $G$ and $X$ can include more than one physical contribution.

We tested the effect of the starting geometry separately from A1, A2 and the original production calculations. Starting AB with a dome gave an undomed endpoint ($b=0.043$ Å). Relative to the production endpoint, the changes were $-1.06$ meV in static free energy and $-1.47$ MHz in $D$. The energy decrease exceeded the preset 0.5 meV threshold for testing the choice of AB reference. We kept the production reference for the main analysis and used the lower-energy structure only for the substitution test. Starting BA with a dome did not meet the force criterion in the first 150 ionic steps. These runs therefore give neither an accepted spread across the selected starts nor a paired control value.

With maps, margins and models fixed, replacing only the aligned $6\times6$ AB value of $D$ moves the 21.79° P AB−AA site–site departure from −8.42 to −6.95 MHz before the local-registry correction (main text, Sec. 5). This falls just inside the inherited 7.03 MHz margin. The largest undomed $8\times8/6\times6$ ratio rises to 1.248. The archive twist_stage1b_controls_20261107.tar.gz contains only the twelve isolation controls. Its

tables/signed_contrasts.csv file gives the seven signed contrasts and their scales. The equations above give the complementary orders. The AB endpoint, BA convergence history and reference substitution are documented in twist_manuscript_companion_20261206.zip.

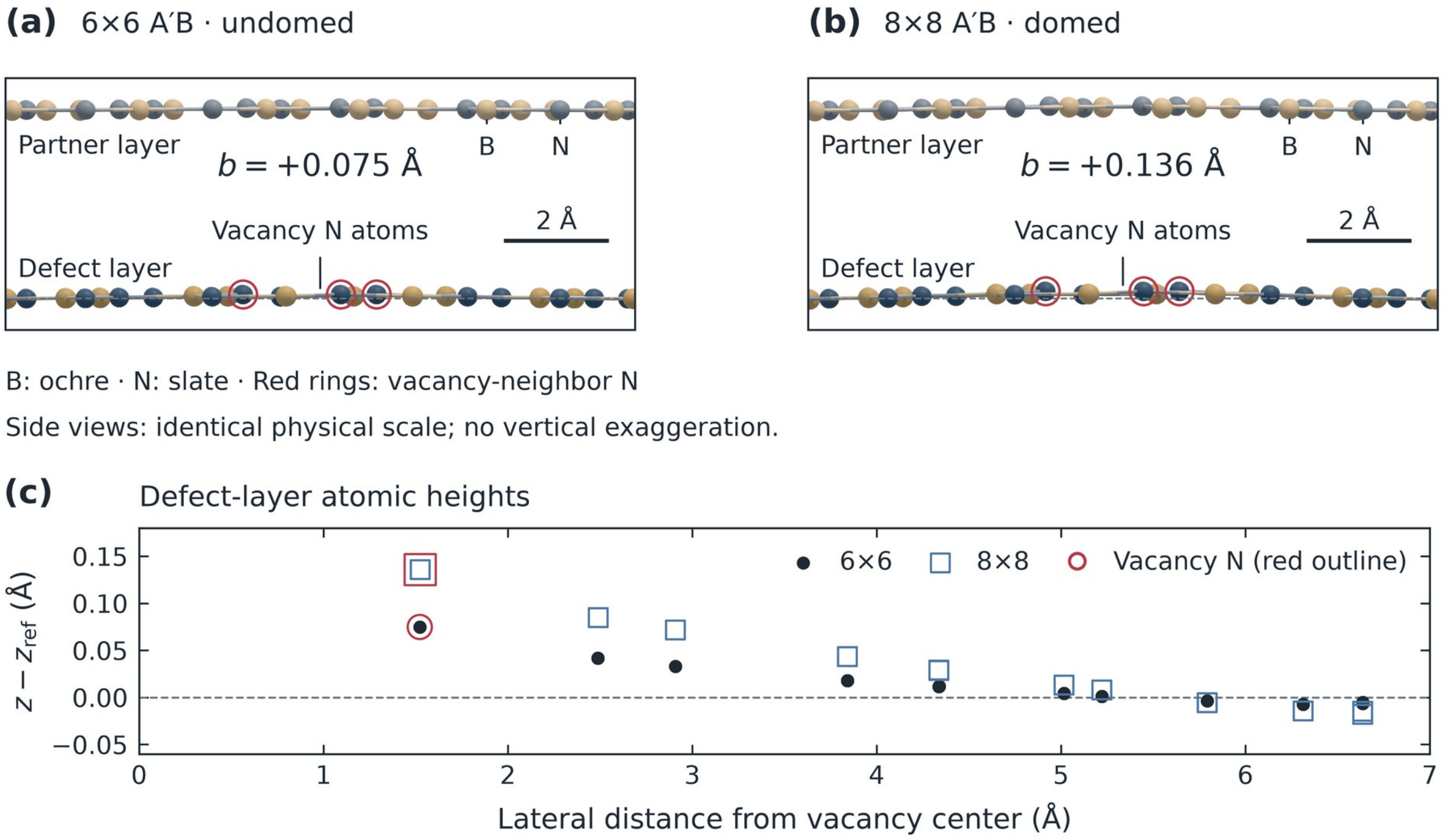

Figure S1. The frozen 6×6 A′B structure and the structure from the accepted, clean 8×8 rerun are shown at the same scale. Red outlines mark the three N atoms next to the vacancy. The dome height $b$ increases from +0.075 to +0.136 Å between the two structures. The profiles include all defect-layer atoms within 7 Å, with filled circles for 6×6 and open squares for 8×8. The dashed line marks zero for the original componentwise-wrapped annular reference. Cell size and geometry change together, so the comparison cannot isolate the effect of doming.

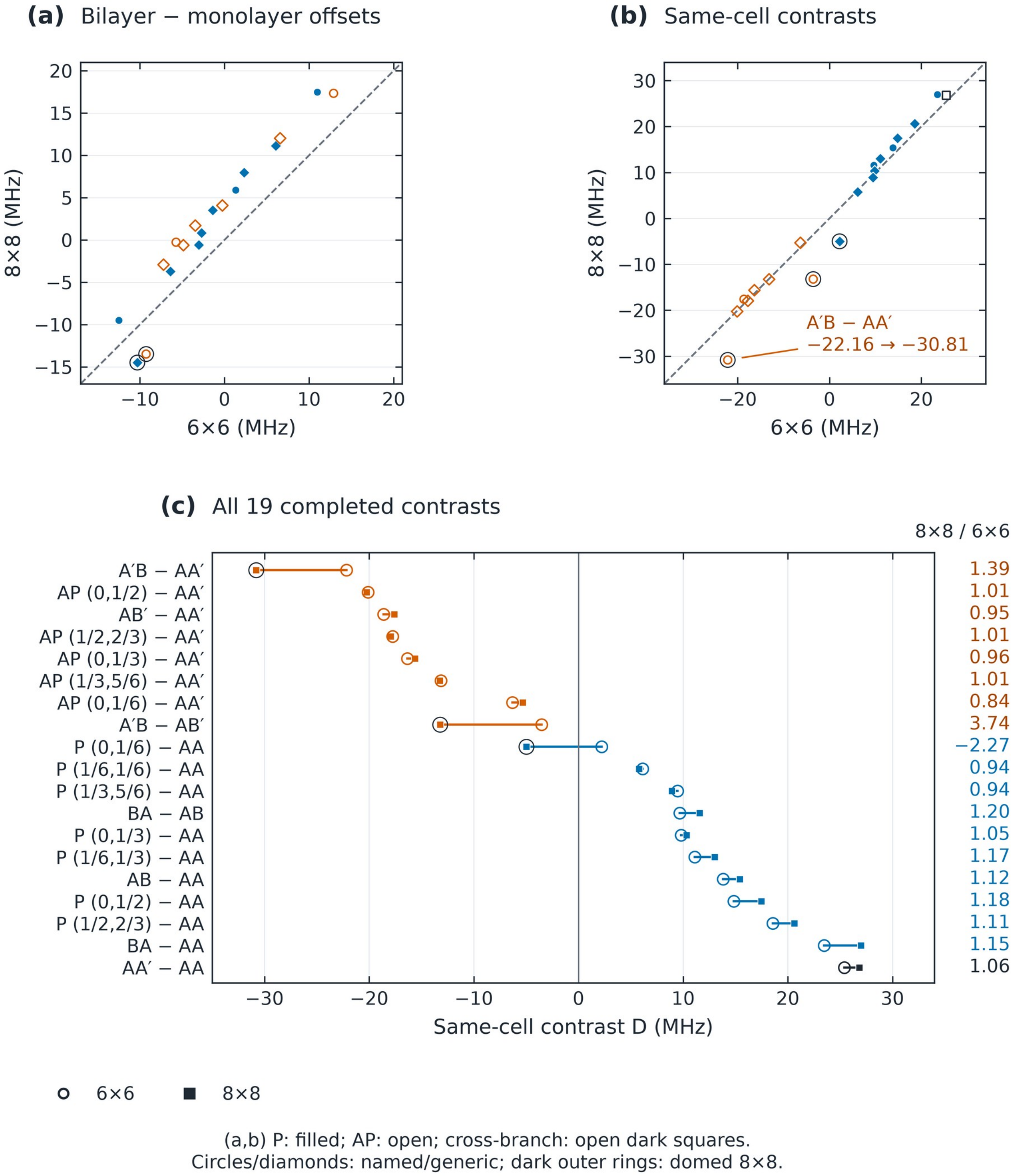

Figure S2. Cell-size dependence for all 18 aligned offsets and 19 aligned contrasts with completed calculations. Dashed lines mark equality. In (a,b), filled blue symbols denote P and open orange symbols denote AP. Circles identify named registries, diamonds identify generic registries and open dark squares mark cross-branch contrasts. In (a–c), outer rings mark domed 8×8 endpoints. Panel (c) includes every paired contrast and ratio, including the −30.81 MHz contrast and the sign reversal for P(0,1/6)−AA. Two AP calculations were unfinished (Data Tables S3(b) and S9).

## S5. Functional sensitivity

We evaluated HSE06 at fixed PBE-D3 geometries for the 6×6 monolayer and the AA, AB, BA and AA′ bilayers. AB′, A′B and the generic registries remain untested. Figure 3 of the main text compares the four paired offsets and the available contrasts. All values are in tables/Table_S10.csv. Each difference compares calculations with the same cell and functional, so we apply no correction to the contrasts for the HSE06 error in absolute $D$. HSE06 brings the mean first-shell nitrogen $A_{zz}$ closer to experiment. This improvement does not calibrate the bilayer differences. We retain the convention that includes core polarization for our primary results.

## S6. Twisted-cell interpretation

The 7.34°, 9.43° and 21.79° cells differ in both defect spacing and local registry. These finite cells therefore cannot establish a converged angular dependence. We label each site by the nearest available registry. Apart from AA and AA′, the sites lie 0.19–0.55 Å from their ideal registries. We omit comparisons that require the held 7.34° AA reference. The 21.79° cells have no usable monolayer reference, and the 13.17° states serve only as diagnostics (Fig. S3).

At the two smaller angles, AP contrasts agree with the aligned 6×6 reference to within 0.84 MHz. Using the domed 8×8 A′B reference gives a residual of +7.8 to +8.0 MHz. For each twisted quantity we use C from its aligned counterpart, or the class maximum if no counterpart exists. Twisted-cell convergence remains untested. At 21.79°, the site-minus-aligned-reference contrasts have residuals of −7.95, −7.12, +2.07 and +3.95 MHz for P AB, P BA, AP AB′ and AP A′B, respectively. Correcting the aligned comparison for the local registry gives −4.94, +1.42, +1.21 and −0.78 MHz in the same order. Subtracting the AA and AA′ site–reference shifts (+0.47 and −5.05 MHz) gives site–site departures of −5.41 MHz for P AB−AA and +6.26 MHz for AP AB′−AA′. The AP departure still exceeds its inherited 6.01 MHz margin. These comparisons use different residuals from the full map fit.

For six named sites per angle, the RMS residuals of the corrected offsets against 6×6 and 8×8 are 3.57 and 4.17 MHz at 7.34°, and 1.84 and 6.12 MHz at 9.43°. Their respective means are +3.25 and −0.04 MHz at the first angle, −1.47 and −4.76 MHz at the second. The 8×8 residuals range from −9.21 MHz (9.43° P BA) to +7.59 MHz (7.34° A′B). Both endpoints of every 7.34° and 9.43° comparison in Fig. 5 of the main text had SCF flags during relaxation, leaving an unquantified path uncertainty. Data Tables S11(a–c) give all site coordinates, contrasts and margins. Data Tables S12 and S4 list state diagnostics and rejected attempts. Rejected trajectories cannot establish state absence or energy ordering.

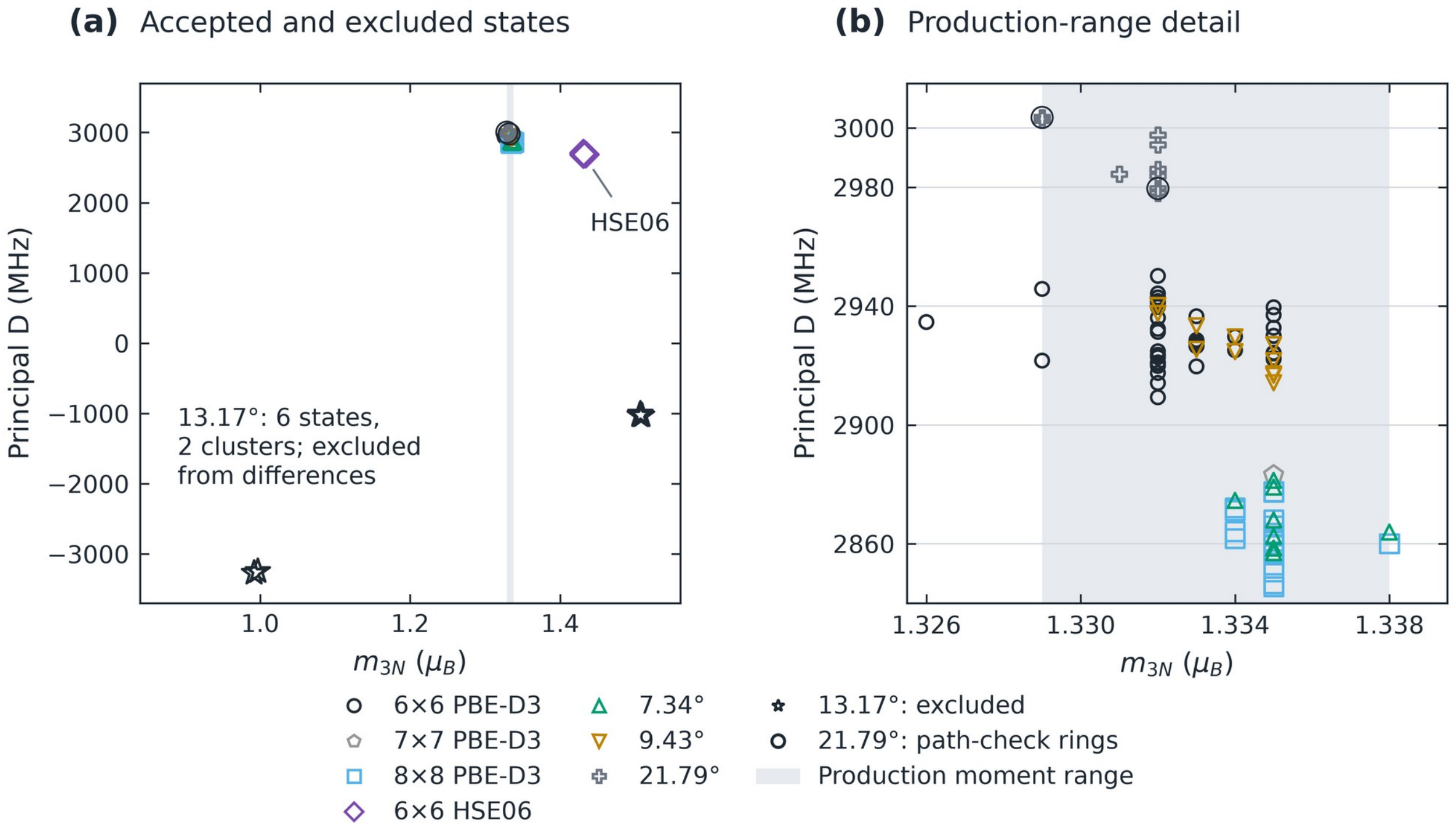

Figure S3. State diagnostics for 102 accepted calculations after excluding the held 7.34° AA reference. The six 13.17° states appear here for diagnosis only and do not enter production differences. Panel (b) enlarges the range of the PBE production results. Pentagons mark 7×7 cells and squares mark 8×8 cells. Outer rings identify the two 21.79° path checks at their calculated coordinates. The shaded moment range is a visual guide. We did not use it as an acceptance criterion or to assess the HSE06 moments. Rejected first attempts are omitted. Markers at identical coordinates overlap.

## S7. Conditional moiré and sensing model

### Registry fit and assumptions

Within each branch, $C_{3v}$ symmetry expands the ten irreducible 6×6 PBE tensor differences to 36 shifts. The fit uses no 8×8 or HSE06 inputs. Two Fourier shells (twelve coefficients per branch) gave the lowest cross-validation RMS error on the worse-performing branch, with no ridge penalty (Fig. S4). We measured the error using the tensor Frobenius norm divided by 3. For the scalar principal-ΔD, the cross-validation RMS errors were 1.50 MHz (P) and 0.84 MHz (AP). At named registries, errors reached 1.90 MHz in the fit and 2.82 MHz (P) or 2.98 MHz (AP) in held-out tests. We report the computed values at these registries. The map uses a 0.25 MHz stabilizer tolerance, separate from the threefold test used to validate tensors.

We take hyperfine differences from the nearest computed registry. For relaxation we use a three-shell GSFE fit [18], a 64×64 grid and provisional Lamé constants $\lambda = 3.5$, $\mu = 7.0\,\text{eV Å}^{-2}$. The spectra and sensitivities exclude the exploratory strain couplings, including the uncalibrated E-type term. We relax each branch on its own energy landscape and attach no physical significance to the small PBE-D3 reversal in the ordering of AA′ and AB (Data Table S15) [19,20].

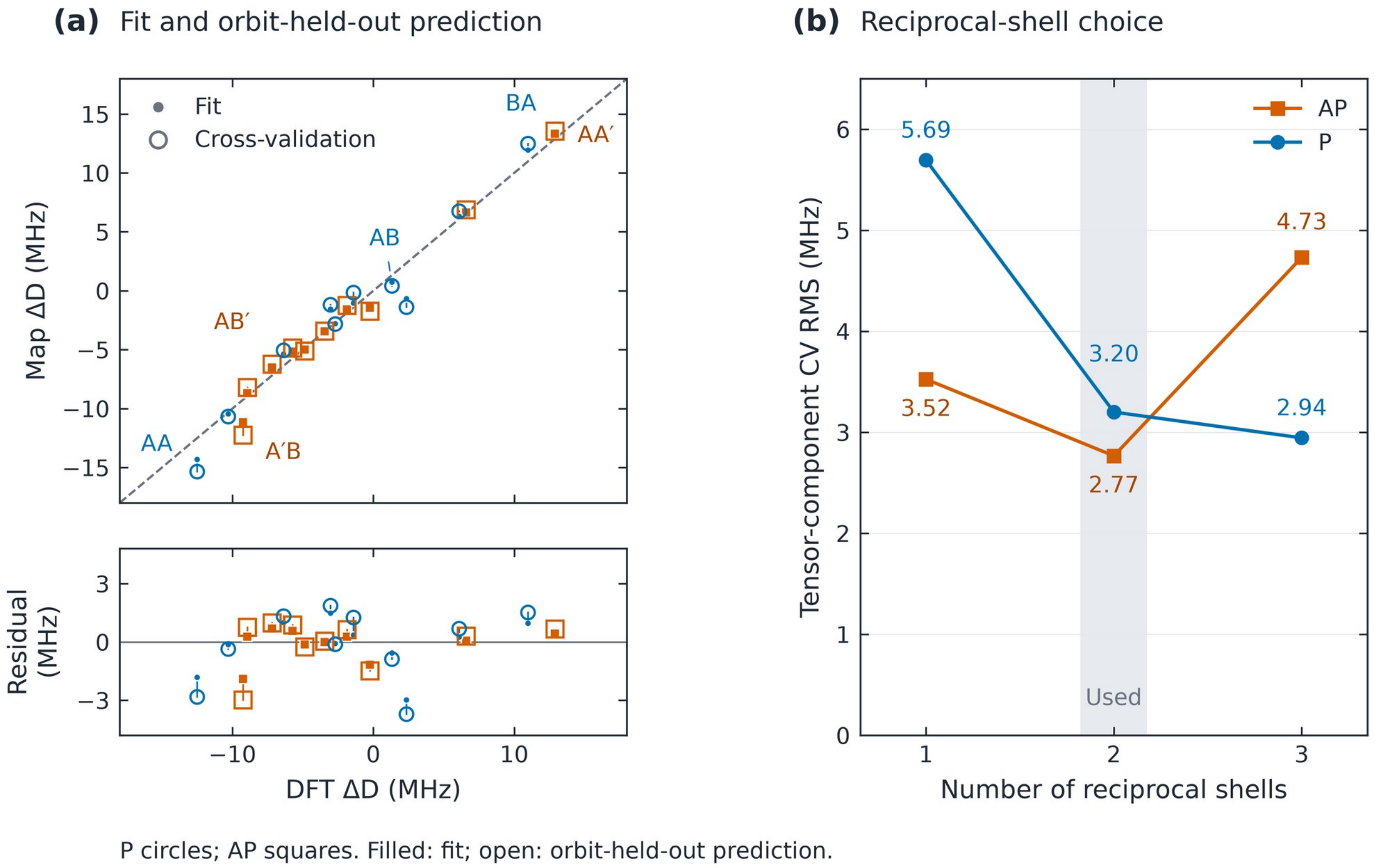

Figure S4. Registry-map fit and cross-validation. Small filled symbols give principal $\Delta D$ from the fit at ten DFT registries per branch. Large open symbols show predictions with each orbit held out. Residuals appear below. Counting all 36 symmetry-unfolded records per branch gives principal-$\Delta D$ RMS errors of 1.50 MHz (P) and 0.84 MHz (AP) in cross-validation. Weighting the ten points equally gives 1.80 and 1.20 MHz. Panel (b) shows the tensor-component cross-validation error (RMS) versus shell count. We used two shells. Blue circles denote P and orange squares AP. Refitting reproduces the archived predictions within $10^{-6}$ MHz. For named registries we use DFT directly.

To sample 64 distinct boron sites in the defect layer for each spectrum, we snap the R2 points $\mathrm{frac}[0.5+k(1/\rho,1/\rho^2)]$, with $\rho=1.324717957244746$ and $k \geq 1$, to the nearest B sites and discard duplicates. The window covers $K \times K$ moiré cells, with $K=\max[1,\lceil\sqrt{8\times 64/n_{\mathrm{B}}}\rceil]$, where $n_{\mathrm{B}}$ is the ratio of moiré to primitive-cell area. Above $\delta=7.99°$ the moiré period is shorter than three assumed defect extents, so results there are extrapolations. We weight sites equally and do not model their thermodynamic populations.

The operating point is 300 K and $10^{11}$ $cm^{-2}$ with a 50 mT field along $c$. We use $D_{\mathrm{ref}}=3480$ MHz with a temperature slope of −0.623 MHz $K^{-1}$ [21,22], $g=2.0023$, and first-shell $^{14}N$ hyperfine components of (87.0, 45.5, 47.0) MHz along the radial, tangential and normal directions [23,24]. In the 20–320 K scan, we hold the static $\Delta D$ fixed and extrapolate the reference linearly. We have not tested that extrapolation against low-temperature measurements of $D$.

For the sweeps in Fig. S5 we assume $T_2=100$ ns (measured Hahn-echo values are 46–62 ns), a Gaussian strain width of 12.74 MHz (30 MHz FWHM) [25] and a charge width of 2.0 MHz per $10^{12}$ $cm^{-2}$. We set the dipolar prefactor to one and omit phonon broadening. For readout we assume a continuous-wave (CW) contrast of 0.01, a photon rate of $10^9$ $s^{-1}$, a Ramsey readout factor $C_{\mathrm{eff}}=0.02$ and an overhead $t_{\mathrm{oh}}=1$ μs. The optical polarization is $p_0=0.8$ [26]. Data Tables S1.13 and S14 document the status of each parameter.

Strain and density-dependent charge broadening add in quadrature. In the model this Gaussian noise dephases single-quantum (SQ) coherences alone, and extrinsic $E=0$. The apparent protection of double-quantum (DQ) coherence therefore comes partly from these assumptions. The predicted density dependence is specific to this noise model [25,27]. We use 9.4 MHz for comparison because it is one fifth of the nominal 47 MHz hyperfine spacing. Its use as a detection limit has not been validated. The archived alternative, 6.3 MHz, comes from the modeled linewidth.

### Ramsey calculation and sampling uncertainty

The 81×81 Hamiltonian couples the electron to three $^{14}N$ nuclei and includes the nuclear Zeeman interaction. We do not simulate driven pulses. Among the electron-only states, we label the one with the largest $m_{s'}=0$ weight as state 0, taking $m_{s'}$ along the principal $z'$ axis. We label the remaining two states − and + in order of increasing energy. We assign each full eigenstate by its largest electron-manifold projection and require 27 states in each manifold. The residual $F_{iju}$ is the full eigenfrequency minus its electron-only value $\epsilon_{ij}$. For the transition a→b, we take (a,b)=(0,−) for SQ and (−,+) for DQ and define $\nu_i=|\epsilon_{ib}-\epsilon_{ia}|$. The normalized projected nuclear vectors ψ then give the coherence factor for unpolarized nuclei

$$h_i^{ab}(\tau)=\sum_{u,v=1}^{27}\frac{|\langle\psi_{iau}|\psi_{ibv}\rangle|^2}{27}\exp[2\pi i s_i(F_{ibv}-F_{iau})\tau],$$

$$\mathcal{C}_{ab}(\tau)=\frac{1}{64}\sum_i e^{2\pi i(\nu_i-\bar{\nu})\tau}h_i^{ab}(\tau).$$

Here $\bar{\nu}=64^{-1}\sum_i \nu_i$ is the mean over sites. The factor $s_i$ retains the sign lost when we take the positive frequency $\nu_i$. We express frequencies in Hz and $\tau$ in seconds. The resulting visibility is

$$V=|\mathcal{C}|e^{-\tau/T_{2,\text{eff}}}e^{-(2\pi\sigma_G\tau)^2/2},T_{2,\text{eff}}=T_2^*/\Delta m,$$

where $T_2^*=1/(\pi\,\text{FWHM}_\text{L})$ and $\text{FWHM}_\text{L}$ is the Lorentzian width. We use the inhomogeneous width $\sigma_G$ for SQ and set it to zero for DQ. The ideal response and sensitivity are

$$F_Q=(2\pi\Delta m\gamma_e\tau)^2V^2,\eta=\left[\frac{C_{\text{eff}}^2F_Q}{\tau+t_{\text{oh}}}\right]^{-1/2},$$

with $\gamma_e$ in Hz $T^{-1}$, $\Delta m=1$ for SQ and 2 for DQ. We normalize to one spin. For each full curve we find the global optimum and refine it locally using three points on the logarithmic Fisher rate. Sensitivity ratios use the matched $\Delta D=\Delta A=0$ reference.

For CW readout, we minimize $\sqrt{R}/|\partial R/\partial B|$ ($\text{T}/\sqrt{\text{Hz}}$) over the ODMR spectrum. Here $R$ is the assumed photon rate multiplied by the photoluminescence, normalized to unity off resonance. We normalize contrast to the deepest dip in the matched reference at each temperature and density, then keep that normalization fixed when taking the field derivative. The archived ramsey_model label incorrectly describes a separable secular product. The numerical results use the projected Hamiltonian above. In the temperature scans we vary only the electron frequencies and retain the hyperfine overlaps at the reference temperature.

For the paired jackknife, we group sites by their zero-based index modulo eight. Each replicate drops the same group from sample and reference, weights the remaining 56 sites equally and repeats the global optimization. For the paired ratios $\theta_g=\eta_g/\eta_{\text{ref},g}$, the jackknife estimate is $\text{SE}=\sqrt{(7/8)\sum(\theta_g-\text{mean}\,\theta)^2}$. This tests sensitivity to the sampled positions. It excludes map and path uncertainty. As a check, setting $\Delta D=\Delta A=0$ gives exactly zero shifts and unit sensitivity ratios in all 6912 combinations.

In the earlier structural tests, we lowered principal $D$ by 2, 5 or 9 MHz at four AA-type nodes (mean separation ≥3.54 Å), keeping $E$, tilt and trace fixed. The 9 MHz shift broadened rigid-P spectra by 10.61–17.19 MHz. We imposed these shifts to test sensitivity and kept the DFT values unchanged (main Sec. 6).

In follow-up tests on 7 November, SQ sensitivity ratios exceeded one in all 138 ensembles. These included the baseline, fits with one registry orbit held out, and substitution of the measured higher-energy AA endpoint. The primary dataset remained fixed. Omitting the AP (0,1/6) orbit moved the relaxed-AP optimum at 0.9° from the revival to the short-time branch. The eight jackknife replicates shifted from two short-time and six revival optima to four of each. These comparisons do not give confidence intervals.

For a separate set of 39 ensembles we added $H_Q/h=\sum_k \boldsymbol{I}_k\cdot\boldsymbol{Q}_k\cdot\boldsymbol{I}_k$. The 25 K ENDOR parameters are $C_q=1.96$ MHz and signed asymmetry $\eta_Q=-0.070$, with local $x \parallel c$, $z$ along the dangling bond and $Q_{\text{diag}}=(-0.5243,-0.4557,+0.98)$ MHz [23]. We used this tensor alone and with the bilayer-minus-monolayer DFT electric-field gradient (EFG) increments, with nuclear quadrupole moment $Q_N=20.44$ mb [28]. DFT reverses the minor-axis order and therefore cannot validate the experimental assignment.

On the quarter grid, quadrupole-on ratios relative to matched references were 1.311–1.625 for SQ and 0.998987–1.002973 for DQ. The largest change in normalized SQ sensitivity was 1.56%. The full ensembles retained their optimal branches, and all eight relaxed-AP jackknife replicates at 0.9° favored revivals. Interchanging the two minor axes in the ENDOR tensor changed the ratios by at most 0.0138% (SQ) and 0.000794% (DQ), with no further branch changes. Extrapolation to 300 K and the EFG model remain sources of uncertainty. We did not combine the quadrupole tests with the map and path scenarios. The companion inventory (A1–A3) lists the results of each analysis.

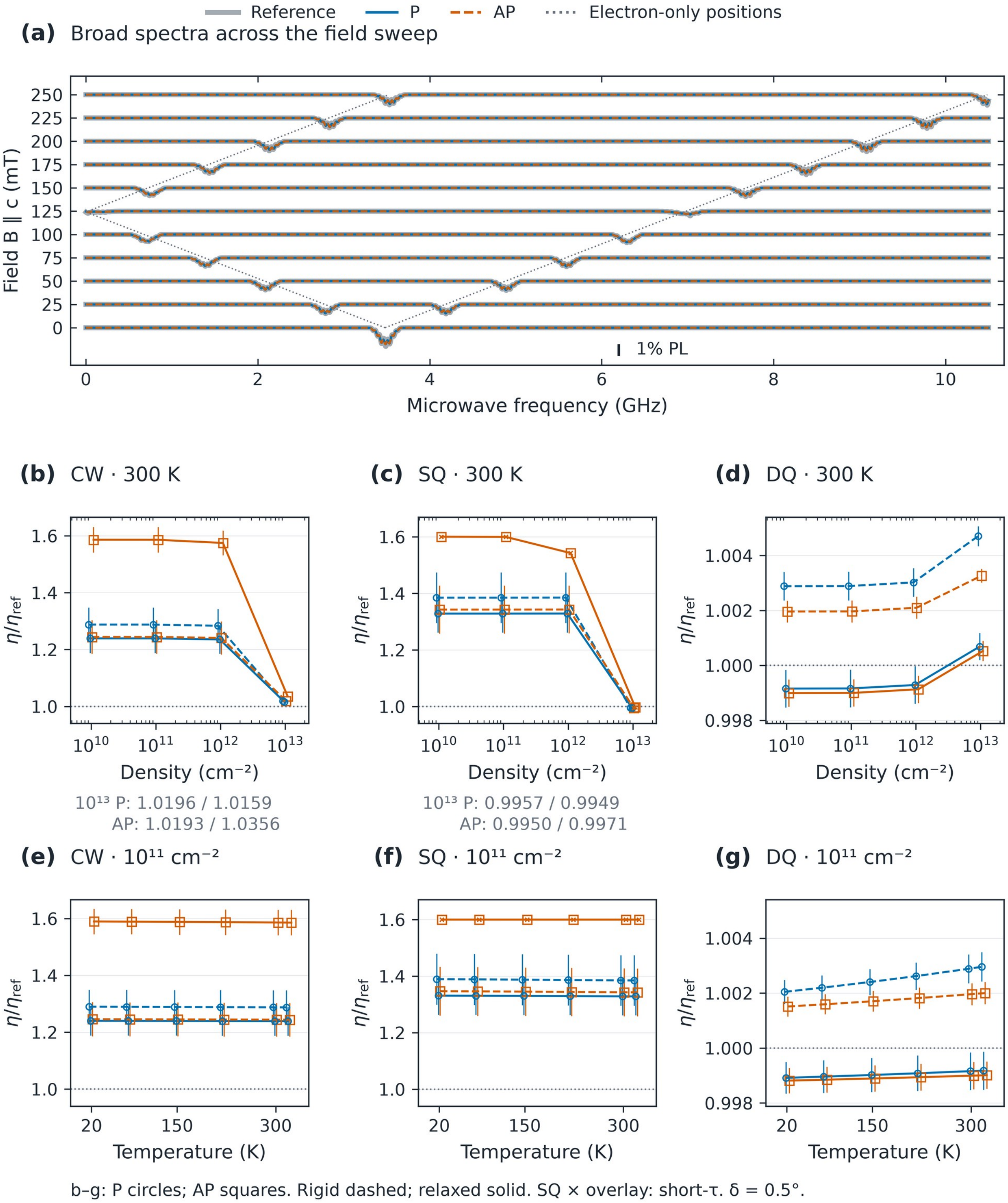

Figure S5. Dependence on field, density and temperature in the fixed model. Panel (a) compares the reference spectrum with the rigid P and AP spectra. The vertical bar marks 1% PL contrast, and dotted lines mark the electron-only reference positions. The upper 250 mT line extends beyond the saved frequency window. In (b–g), circles denote P and squares AP. Dashed lines show rigid structures and solid lines relaxed structures. Crosses mark SQ optima on the short-time branch. Small horizontal offsets show all four settings even where their values nearly coincide. The $10^{13}$ $cm^{-2}$ values below (b,c) give rigid and relaxed results for each branch. The paired-group jackknife bars exclude map and path uncertainty. The linewidth, readout and restriction of Gaussian dephasing to SQ are model assumptions. The figure data include all 96 scan rows.

## S8. Platforms, relaxation histories and reproducibility

With identical inputs and the same executable, local and Anvil calculations agreed to within $1.7×10^{-7}$ MHz for every tensor component. Changing the executable or the number of ranks locally shifted principal $D$ by up to 0.008533 MHz. Component differences reached $2.7×10^{-4}$ MHz in the Anvil/local comparison with different executables and $6.7×10^{-4}$ MHz in the MKL test (Fig. S6 and tables/Table_S16.csv). We used local monolayer references for 13 Anvil 8×8 bilayers.

We flagged an SCF segment if the energy was nonnumeric, if it jumped by more than 100 eV from the preceding ionic step, or if an iteration beyond the sixth showed a jump of more than 10 eV after $|\Delta E| < 0.01\,\mathrm{eV}$. We found 348 such segments in 30 Anvil relaxations. These affected 12 of the 18 aligned 8×8 bilayers and 18 of the 19 production entries at 7.34° and 9.43°. In four accepted relaxations, atoms moved during a flagged ionic step. Even in these four cases, the largest initial-to-final displacement under the minimum-image convention was below 0.158 Å. The 1.0 Å rejection threshold catches large displacements but can miss small biases.

None of the 53 recorded static SCF checks showed an event. The archived histories place the other 50 local entries among the 54 jobs rechecked on 25 October 2026. The summary records no events, no flags and no changes in the acceptance decisions. We can identify which jobs were checked, but the individual diagnostics needed to replay those checks are no longer available (Data Table S17).

We compared forces at the VASP coordinates using archived Quantum ESPRESSO (QE) 7.5 calculations, without relaxing the structures in QE. For the monolayer and AA′ bilayer, the largest forces along free coordinates were 0.07124 and 0.06996 eV $Å^{-1}$ in QE, compared with 0.00077 and 0.00237 eV $Å^{-1}$ in VASP. Both codes placed the largest spin projections on the three nitrogen atoms next to the vacancy. QE integrated the spin density with a tapered weight ($R \approx 1.090\,\mathrm{bohr}$), whereas VASP partitions it differently. This comparison provides no independent ZFS tensor.

For the original analysis we used Python 3.11.15, NumPy 1.26.4, SciPy 1.17.1, pandas 3.0.5, ASE 3.29.0, Matplotlib 3.11.1 and spglib 2.7.0. We prepared the revised figures with Python 3.12.14, NumPy 2.3.5, pandas 2.2.3, Matplotlib 3.11.2, Pillow 13.0.0 and Blender 5.2.0, and the documents with Pandoc 3.11 and LibreOffice 26.8-dev. Outstanding checks include slab-height convergence, a tensor calculated with an independent code, spin decontamination, full twisted-cell convergence and sampling of the remaining geometry branches.

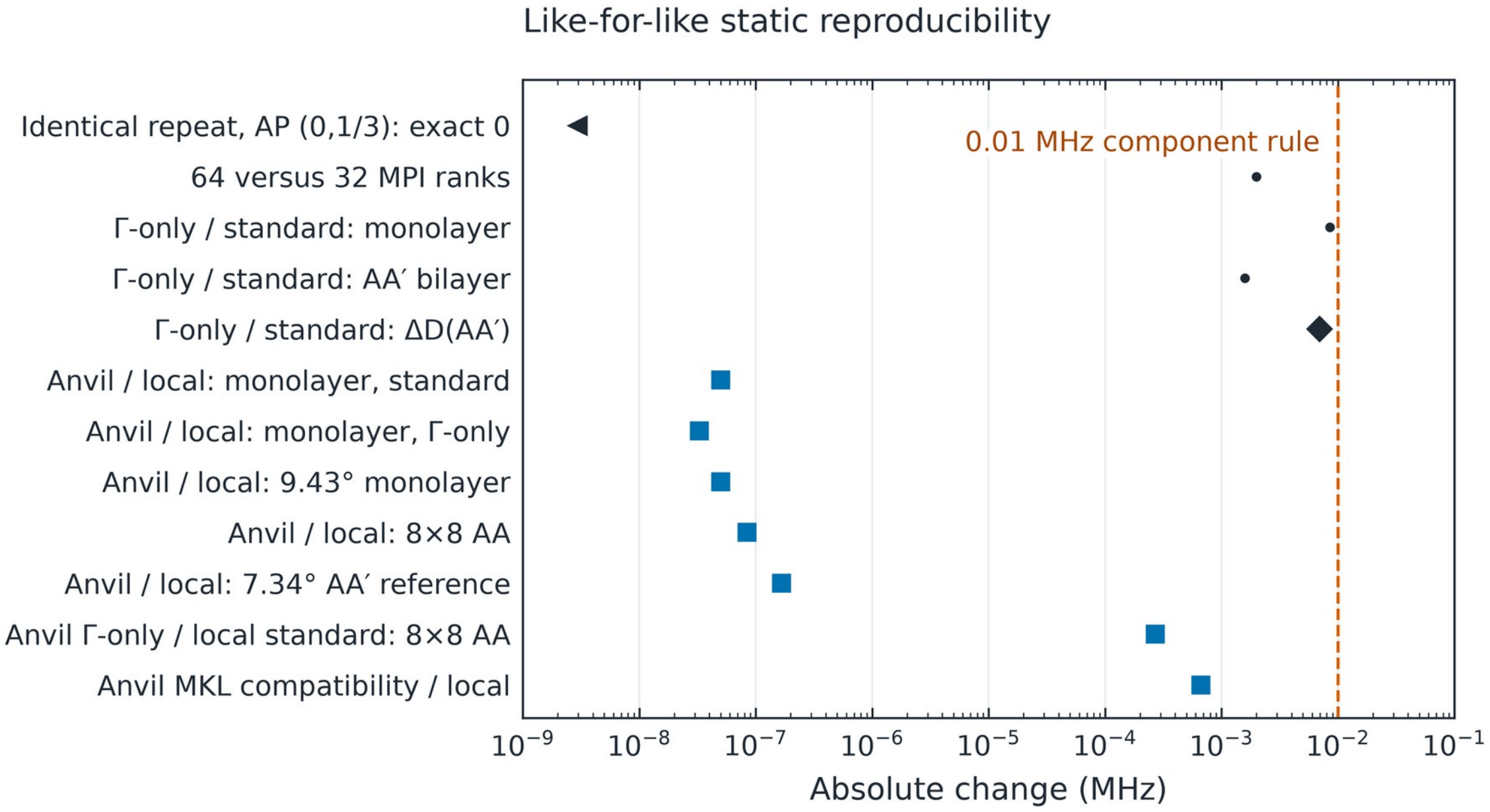

Figure S6. Reproducibility of fixed-geometry calculations. Circles show changes in principal $D$, the diamond shows the change in $\Delta D$, and squares mark the largest change in any tensor component. The dashed line at 0.01 MHz gives the threshold for individual components. The scalar changes show the reproducibility of the derived quantities. The leftmost marker corresponds to exactly zero. These checks use fixed structures and cannot exclude bias introduced during relaxation.

## S9. Descriptive N–N geometry checks

After the main analysis, we revisited the structures saved on 5 November. For each vacancy, we averaged the three minimum-image N–N distances between its nearest nitrogen neighbors. For the 16 undomed pairs, the pooled slope was −3.62 MHz/mÅ ($R^2 = 0.87$, Fig. S7(a)). Separate fits for P and AP, omitted from the figure, gave slopes of −4.06 and −2.45 MHz/mÅ, respectively ($n = 9/7$, $R^2 = 0.92/0.70$). The common monolayer reference affects only the intercept. The N–N distances change by less than a picometer and vary with doming. They are also sensitive to force convergence and to the flagged SCF histories. These fits therefore give neither a causal interpretation nor a correction or uncertainty bound.

We also examined five fixed-geometry calculations along the 8×8 P(0,1/6) relaxation path (Fig. S7(b)). The dome height increased from $b = 0.077$ Å in frame A to 0.092, 0.110 and 0.125 Å in frames B–D. The final structure reached $b = 0.141$ Å. Along the path, $D$ generally decreased as the mean N–N distance increased ($R^2 = 0.98$). From frame C to D, however, the N–N distance decreased while $b$ continued to increase. Because these coordinates vary together, the trend cannot be attributed to N–N distance alone. We used neither this fit nor the pooled fit to revise the reported values, margins, maps or models. Companion analysis collection A4 gives the data for each pair and frame.

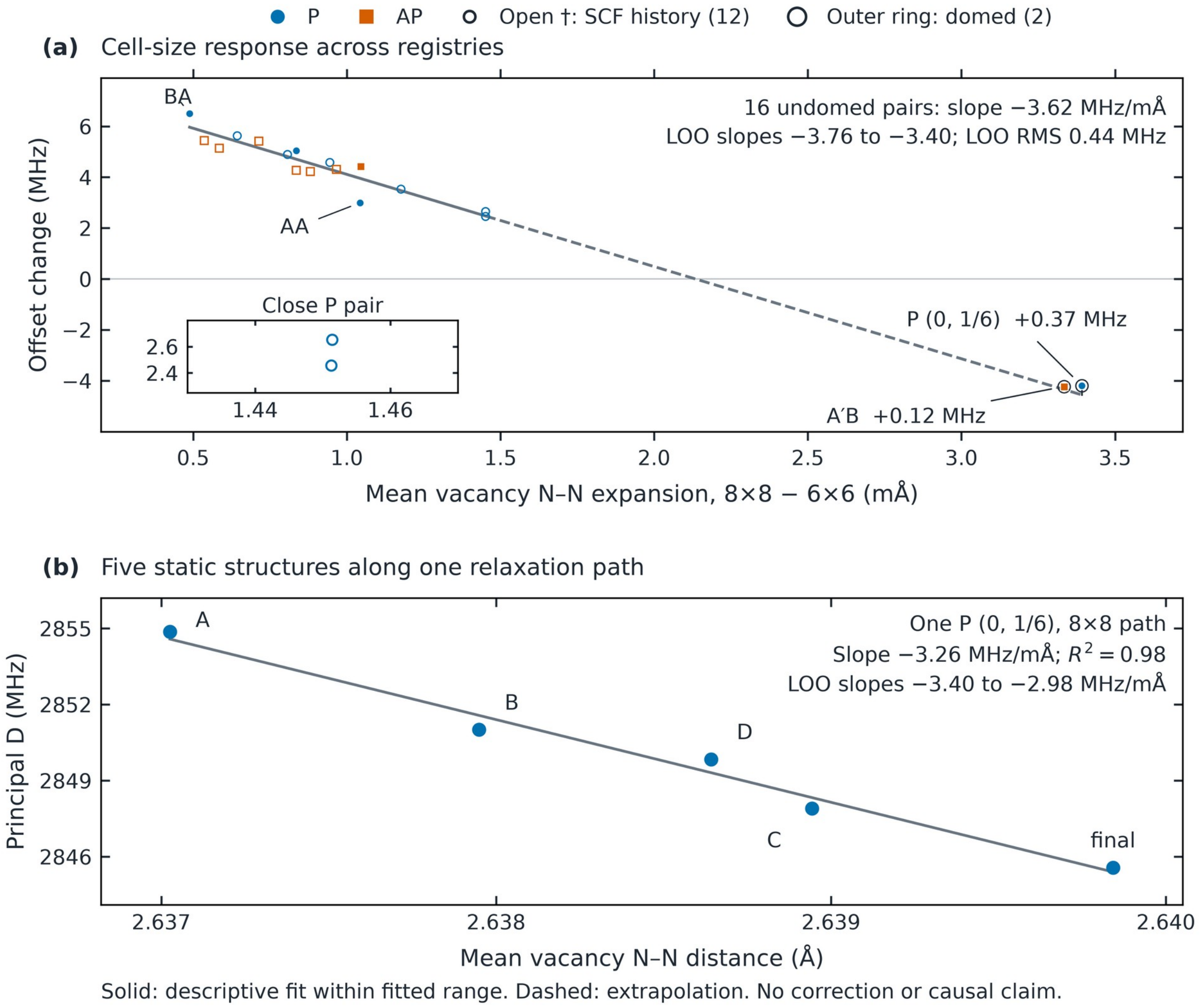

Figure S7. Vacancy-neighbor N–N distances and principal $D$. (a) Changes in the monolayer-referenced offsets for all 18 completed cell-size pairs. Circles denote P and squares AP. Open symbols identify 12 pairs with flagged SCF histories, and outer rings mark the two domed endpoints. The solid line fits the 16 undomed pairs, $y = 7.74 - 3.62\,x$, with $x$ in mÅ and $y$ in MHz ($R^2 = 0.87$). The dashed extension and uncapped vertical lines show how far the domed pairs fall from the fit. The inset separates the closest P pair in the same units. (b) Principal $D$ for five structures along one relaxation path at fixed cell size and registry. The line describes this path alone. LOO RMS gives the root-mean-square leave-one-out prediction error. The slope range shows how much the slope changes when each point is omitted in turn. It is not a confidence interval. Both panels show the original, unshifted coordinates.

## References

[1] G. Kresse and J. Furthmüller, Efficient iterative schemes for *ab initio* total-energy calculations using a plane-wave basis set, Phys. Rev. B **54**, 11169 (1996).

[2] G. Kresse and J. Furthmüller, Efficiency of ab-initio total energy calculations for metals and semiconductors using a plane-wave basis set, Comput. Mater. Sci. **6**, 15 (1996).

[3] P. E. Blöchl, Projector augmented-wave method, Phys. Rev. B **50**, 17953 (1994).

[4] G. Kresse and D. Joubert, From ultrasoft pseudopotentials to the projector augmented-wave method, Phys. Rev. B **59**, 1758 (1999).

[5] J. P. Perdew, K. Burke, and M. Ernzerhof, Generalized gradient approximation made simple, Phys. Rev. Lett. **77**, 3865 (1996).

[6] S. Grimme, J. Antony, S. Ehrlich, and H. Krieg, A consistent and accurate *ab initio* parametrization of density functional dispersion correction (DFT-D) for the 94 elements H-Pu, J. Chem. Phys. **132**, 154104 (2010).

[7] S. Grimme, S. Ehrlich, and L. Goerigk, Effect of the damping function in dispersion corrected density functional theory, J. Comput. Chem. **32**, 1456 (2011).

[8] J. Heyd, G. E. Scuseria, and M. Ernzerhof, Hybrid functionals based on a screened Coulomb potential, J. Chem. Phys. **118**, 8207 (2003).

[9] J. Heyd, G. E. Scuseria, and M. Ernzerhof, Erratum: “Hybrid functionals based on a screened Coulomb potential” [J. Chem. Phys. 118, 8207 (2003)], J. Chem. Phys. **124**, 219906 (2006).

[10] A. V. Krukau, O. A. Vydrov, A. F. Izmaylov, and G. E. Scuseria, Influence of the exchange screening parameter on the performance of screened hybrid functionals, J. Chem. Phys. **125**, 224106 (2006).

[11] C. A. Rozzi, D. Varsano, A. Marini, E. K. U. Gross, and A. Rubio, Exact Coulomb cutoff technique for supercell calculations, Phys. Rev. B **73**, 205119 (2006).

[12] S. Ismail-Beigi, Truncation of periodic image interactions for confined systems, Phys. Rev. B **73**, 233103 (2006).

[13] T. Sohier, M. Calandra, and F. Mauri, Density functional perturbation theory for gated two-dimensional heterostructures: Theoretical developments and application to flexural phonons in graphene, Phys. Rev. B **96**, 075448 (2017).

[14] S. Vijay, M. Schlipf, H. Miranda, F. Karsai, M. Kaltak, M. Marsman, and G. Kresse, Efficient periodic density functional theory calculations of charged molecules and surfaces using Coulomb kernel truncation, Phys. Rev. B **112**, 045409 (2025).

[15] M. J. Rayson and P. R. Briddon, First principles method for the calculation of zero-field splitting tensors in periodic systems, Phys. Rev. B **77**, 035119 (2008).

[16] Z. Bodrog and A. Gali, The spin–spin zero-field splitting tensor in the projector-augmented-wave method, J. Phys.: Condens. Matter **26**, 015305 (2014).

[17] K. Szász, T. Hornos, M. Marsman, and A. Gali, Hyperfine coupling of point defects in semiconductors by hybrid density functional calculations: The role of core spin polarization, Phys. Rev. B **88**, 075202 (2013).

[18] S. Zhou, J. Han, S. Dai, J. Sun, and D. J. Srolovitz, van der Waals bilayer energetics: Generalized stacking-fault energy of graphene, boron nitride, and graphene/boron nitride bilayers, Phys. Rev. B **92**, 155438 (2015).

[19] G. Constantinescu, A. Kuc, and T. Heine, Stacking in bulk and bilayer hexagonal boron nitride, Phys. Rev. Lett. **111**, 036104 (2013).

[20] S. A. Tawfik, T. Gould, C. Stampfl, and M. J. Ford, Evaluation of van der Waals density functionals for layered materials, Phys. Rev. Materials **2**, 034005 (2018).

[21] A. Gottscholl, M. Kianinia, V. Soltamov, S. Orlinskii, G. Mamin, C. Bradac, C. Kasper, K. Krambrock, A. Sperlich, M. Toth, I. Aharonovich, and V. Dyakonov, Initialization and read-out of intrinsic spin defects in a van der Waals crystal at room temperature, Nat. Mater. **19**, 540 (2020).

[22] A. Gottscholl, M. Diez, V. Soltamov, C. Kasper, D. Krauße, A. Sperlich, M. Kianinia, C. Bradac, I. Aharonovich, and V. Dyakonov, Spin defects in hBN as promising temperature, pressure and magnetic field quantum sensors, Nat. Commun. **12**, 4480 (2021).

[23] I. N. Gracheva, F. F. Murzakhanov, G. V. Mamin, M. A. Sadovnikova, B. F. Gabbasov, E. N. Mokhov, and M. R. Gafurov, Symmetry of the hyperfine and quadrupole interactions of boron vacancies in a hexagonal boron nitride, J. Phys. Chem. C **127**, 3634 (2023).

[24] A. Durand, T. Clua-Provost, F. Fabre, P. Kumar, J. Li, J. H. Edgar, P. Udvarhelyi, A. Gali, X. Marie, C. Robert, J. M. Gérard, B. Gil, G. Cassabois, and V. Jacques, Optically active spin defects in few-layer thick hexagonal boron nitride, Phys. Rev. Lett. **131**, 116902 (2023).

[25] A. Haykal, R. Tanos, N. Minotto, A. Durand, F. Fabre, J. Li, J. H. Edgar, V. Ivády, A. Gali, T. Michel, A. Dréau, B. Gil, G. Cassabois, and V. Jacques, Decoherence of $V_{\mathrm{B}}^{-}$ spin defects in monoisotopic hexagonal boron nitride, Nat. Commun. **13**, 4347 (2022).

[26] T. Clua-Provost, Z. Mu, A. Durand, C. Schrader, J. Happacher, J. Bocquel, P. Maletinsky, J. Fraunié, X. Marie, C. Robert, G. Seine, E. Janzen, J. H. Edgar, B. Gil, G. Cassabois, and V. Jacques, Spin-dependent photodynamics of boron-vacancy centers in hexagonal boron nitride, Phys. Rev. B **110**, 014104 (2024).

[27] E. Bauch, C. A. Hart, J. M. Schloss, M. J. Turner, J. F. Barry, P. Kehayias, S. Singh, and R. L. Walsworth, Ultralong dephasing times in solid-state spin ensembles via quantum control, Phys. Rev. X **8**, 031025 (2018).

[28] P. Pyykkö, Year-2017 nuclear quadrupole moments, Mol. Phys. **116**, 1328 (2018).